\documentclass[11pt]{article}
\usepackage{comment}
\usepackage[margin=2.5cm]{geometry}
\usepackage[toc,page]{appendix}
\usepackage{amsmath,amsfonts,breqn,comment,cancel,mathtools,amssymb,extarrows,mathtools,graphicx,subfigure,setspace,bbold,physics}
\usepackage{cite}
\usepackage{slashed}
\usepackage[dvipsnames]{xcolor}
\usepackage{hyperref}
\hypersetup{colorlinks=true, linkcolor=blue, citecolor=magenta, linktoc=page}
\usepackage{url}
\usepackage{tikz}
\usepackage{color}
\usepackage{arydshln,leftidx,mathtools}
\usetikzlibrary{decorations.pathreplacing}
\numberwithin{equation}{section}
\newcommand{\be}{\begin{equation}}
	\newcommand{\bea}{\begin{eqnarray}}
		\newcommand{\eea}{\end{eqnarray}}
	\newcommand{\ba}{\begin{align}}
		\newcommand{\ea}{\end{align}}
	\newcommand{\ee}{\end{equation}}

\usepackage{chngcntr}
\begin{document}
\onehalfspacing
\begin{titlepage}
	\thispagestyle{empty}

%
	
	\vspace{.4cm}
	\begin{center}
		\noindent{\Large \textbf{Entanglement Contours in Nonrelativistic Gaussian Field Theories}}\\
		
		\vspace*{15mm}
	\end{center}
	\begin{center}
{Sare Khoshdooni$^{a,b}$,  Komeil Babaei Velni$^a$ and M. Reza Mohammadi Mozaffar$^a$

}
\end{center}
\vspace*{0.1cm}

\begin{center}
{\it $^a$ Department of Physics, University of Guilan, P.O. Box 41335-1914, Rasht, Iran\\
  $^b$ School of Quantum Physics and Matter, Institute for Research in Fundamental Sciences (IPM), P.O.Box 19395-5531, Tehran, Iran
		}
		
		\vspace*{0.5cm}
		{E-mails: {\tt\{sare.khoshdooni@webmail., babaeivelni@, mmohammadi@\}guilan.ac.ir}}%
\end{center}

\begin{abstract}
We study the contours of the entanglement entropy and the capacity of entanglement in one-dimensional nonrelativistic Gaussian field theories. In bosonic and fermionic Lifshitz theories, the ground-state contours peak near the entangling boundaries, and their spatial extent depends on the dynamical exponent. After global mass quenches, quasi-particle predictions capture the overall evolution, with local deviations. In the finite-density Schr\"odinger theory, the half-line contours distinguish the boundary conditions. Both vanish at a Dirichlet wall and can remain nonzero at a Neumann wall. The contour of the capacity of entanglement can also exceed the contour of the entanglement entropy locally. In the nonlocal scalar model, at fixed subsystem size and in the limit of strong nonlocality, the contour of the entanglement entropy grows linearly with the nonlocality parameter, while the contour of the capacity of entanglement approaches unity at each site. Across these models, the contours reveal how entanglement entropy and capacity of entanglement are distributed within the subsystem, information absent from their totals.
\end{abstract}
	
\end{titlepage}
\newpage

\tableofcontents
\noindent
\hrulefill

\section{Introduction}\label{intro}

Quantum entanglement is a fundamental feature of quantum mechanics and quantum field theory, encoding nonlocal correlations between different parts of a quantum system. If the Hilbert space of a pure state $|\psi\rangle$ factorizes as $\mathcal H=\mathcal H_A\otimes\mathcal H_{\bar A}$, the state of a subsystem $A$ is described by the reduced density matrix $\rho_A=\operatorname{Tr}_{\bar A}|\psi\rangle\langle\psi|$. The von Neumann entanglement entropy,
\begin{equation}
    S_A=-\operatorname{Tr}(\rho_A\log\rho_A),
\end{equation}
is a standard measure of the entanglement between $A$ and its complement and has played an important role in quantum field theory, condensed matter physics, critical phenomena, and nonequilibrium dynamics~\cite{Horodecki:2009zz,Calabrese:2009qy,Nishioka:2018khk,Casini:2022rlv}.

A complementary quantity is the capacity of entanglement, which quantifies the fluctuations of the modular Hamiltonian $H_A$, defined through $\rho_A=e^{-H_A}$, and is given by
\begin{equation}
    C_A=\langle H_A^2\rangle-\langle H_A\rangle^2.
\end{equation}
In terms of the eigenvalues $p_\alpha$ of the reduced density matrix, entropy and capacity can be expressed as
\begin{equation}
    \begin{aligned}
        S_A&=-\sum_\alpha p_\alpha\log p_\alpha,\\
        C_A&=\sum_\alpha p_\alpha(\log p_\alpha)^2
        -\left(\sum_\alpha p_\alpha\log p_\alpha\right)^2.
    \end{aligned}
\end{equation}
Thus, entropy measures the mean of the modular spectrum, whereas capacity measures its variance\cite{Yao:2010woi}. The two quantities consequently probe different aspects of the reduced state and need not exhibit the same behavior. In particular, the capacity can be obtained from the second derivative of the logarithm of the R\'enyi partition function at $n=1$, where the R\'enyi entropies are defined as
\begin{equation}
    S_n=\frac{1}{1-n}\log\operatorname{Tr}\rho_A^n.
\end{equation}
This formulation is useful in quantum field theory because the R\'enyi quantities can often be accessed through path-integral methods or, for Gaussian states, through correlation functions~\cite{DeBoer:2018kvc,Arias:2023kni}.

Although the total entropy and capacity characterize the reduced state, they do not specify how their contributions are distributed within the subsystem. This motivates the use of entanglement contours, which resolve these global quantities into position-dependent contributions. For a discrete subsystem, the contours of the entanglement entropy and the capacity of entanglement, denoted by $s_A(i)$ and $c_A(i)$, respectively, satisfy
\begin{equation}
    S_A=\sum_{i\in A}s_A(i),
    \qquad
    C_A=\sum_{i\in A}c_A(i).
    \label{sumrule}
\end{equation}
An appropriately defined contour provides information about the spatial distribution of entanglement that cannot be inferred from the total quantities alone. For related developments on entanglement contours and their extensions, see Refs.~\cite{Wen2020ContourModularFlow,KudlerFlam2019HolographicContour,Mo2026Hyperfine,KudlerFlam2020NegativityContour}. In particular, comparing the contour of the entanglement entropy with the contour of the capacity of entanglement allows one to identify spatial regions in which the contributions to the mean and variance of the modular spectrum differ. The construction of entanglement contours has already been explored in several Gaussian systems, including harmonic lattices and free fermionic models, as well as in nonequilibrium settings following global quenches~\cite{Chen:2014,Coser:2017,Giulio:2019,Zambotti:2026vpm}. These developments provide a framework for studying spatially resolved entanglement in quadratic theories. In the present work, we employ this framework to investigate the contours of the entanglement entropy and the capacity of entanglement in a collection of nonrelativistic and spatially nonlocal Gaussian field theories, focusing on how their spatial structures depend on the dispersion relations, subsystem geometry, boundary conditions, and nonequilibrium evolution. Entanglement properties have been explored in a variety of settings beyond conventional relativistic field theories, encompassing modified field theories, nontrivial quantum states, and nonequilibrium dynamics~\cite{Solodukhin:2009sk,Nesterov:2010yi,Boudreault:2021pgj,Berthiere:2023bwn,Hassanpour:2026loj}. It is useful to clarify the terminology concerning the class of theories considered here. Throughout this work, we use the term \emph{nonrelativistic} in a broad sense to refer to theories whose dynamics do not possess Lorentz invariance; we do not require all the models to share Galilean or Schr\"odinger symmetry. This usage includes Lifshitz theories with $z>1$, the finite-density Schr\"odinger field theory, and the spatially nonlocal scalar theory considered below.

Lifshitz field theories provide a natural setting for examining entanglement in systems with anisotropic scaling. Their scaling transformation takes the form
\begin{equation}
    t\rightarrow\lambda^z t,
    \qquad
    x\rightarrow\lambda x,
    \label{eq:scaling-lifshitz}
\end{equation}
where $z$ is the dynamical exponent. For $z=1$, the scaling is compatible with relativistic dynamics, whereas $z>1$ describes anisotropic, nonrelativistic scaling. The resulting dispersion relations modify the correlations and propagation velocities of the modes and consequently affect the entanglement structure. Entanglement and correlation properties of Lifshitz theories have been investigated in various settings, including different entanglement measures, their evolution following global quenches, fermionic models, symmetry-resolved entanglement, and correlations between separated regions~\cite{Fradkin:2006mb,Zhou:2016ykv,MohammadiMozaffar:2017nri,He:2017wla,MohammadiMozaffar:2017chk,MohammadiMozaffar:2019gpn,Angel-Ramelli:2020wfo,Hartmann:2021vrt,Mozaffar:2021nex,Basak:2023otu,Vasli:2024mrf,MohammadiMozaffar:2026osc,Lezgi:2026mtx}. More recently, the total capacity of entanglement has also been studied in bosonic and fermionic Lifshitz theories, revealing a nontrivial dependence on the dynamical exponent and a dynamical behavior consistent with the quasi-particle picture~\cite{7cg6-m7dn}. These results motivate a more detailed investigation of the spatial distributions of entropy and capacity, which are not determined by their total values.


A further setting of interest is provided by the free Schr\"odinger field theory at finite density. Previous studies have investigated the entanglement entropies of an interval on the full line and on the half-line, where the latter geometry admits different physical boundary conditions~\cite{Mintchev:2022xqh,Mintchev:2022yuo}. 
In this work, we extend this setting to the spatial distributions of both entropy and capacity, paying particular attention to the distinction between the Dirichlet and Neumann boundary conditions and to the resulting contour profiles.

Spatially nonlocal scalar field theories provide another setting in which the spatial distribution of entanglement can be substantially different from that of local theories. In particular, previous studies have shown that the ground-state entanglement entropy can exhibit volume-law behavior for sufficiently small subsystems \cite{Shiba:2014,Pirmoradian2024SREE,Pirmoradian2025Structure}, while the total entropy and capacity become approximately independent of subsystem size in the regime of large subsystems \cite{Shiba:2014,MohammadiMozaffar:2024uiy}. These results raise the question of how the crossover between volume-law behavior and saturation is encoded in the spatial contours. The contour construction provides a way to distinguish contributions distributed throughout the subsystem from those concentrated near its entangling boundaries.

The organization of the paper is as follows. In Sec.~\ref{sec:gaussian-framework}, we introduce the Gaussian formulations used to construct the contours of the entanglement entropy and the capacity of entanglement for bosonic and fermionic systems. Section~\ref{sec:lifshitz} first presents the ground-state profiles of the bosonic and fermionic Lifshitz theories and then examines their global-quench dynamics, using the quasi-particle picture to interpret the results. In Sec.~\ref{sec:schrodinger-contours}, we study the finite-density Schr\"odinger field theory on the full line and half-line. Section~\ref{sec:nonlocal} is devoted to the spatially nonlocal scalar theory and its analytical and numerical contour results. Finally, we summarize our findings and discuss possible extensions in Sec.~\ref{sec:diss}.

\section{Gaussian formulation of entanglement contours}
\label{sec:gaussian-framework}

The theories considered below are quadratic, and the states of interest are Gaussian. For such states, the reduced density matrix of a subsystem is completely determined by the correlation functions restricted to that subsystem~\cite{Casini:2009sr,Eisler:2009vye}. Constructing a spatial contour requires, in addition, a prescription for distributing the contributions of individual entanglement modes over the sites. This prescription involves the spectral data of the restricted correlation matrix and the corresponding mode participation functions. We describe the bosonic and fermionic constructions separately, since they rely on symplectic and ordinary correlation spectra, respectively.

\subsection{Bosonic Gaussian states}
\label{subsec:bosonic-gaussian-framework}

For bosonic Gaussian states, the restricted covariance matrix provides the basic ingredient for constructing the entanglement contours. The states considered here have vanishing first moments. For a subsystem containing $\ell$ sites, we collect the canonical variables into
$\mathbf R_A=(q_1,\ldots,q_\ell,p_1,\ldots,p_\ell)^T$.
The corresponding covariance matrix,
$(\Gamma_A)_{ab}=\frac12\langle\{R_{A,a},R_{A,b}\}\rangle$,
takes the block form
\begin{equation}
\Gamma_A=
\begin{pmatrix}
X_A&M_A\\
M_A^T&P_A
\end{pmatrix},
\label{eq:bosonic-covariance-matrix}
\end{equation}
where $(X_A)_{rs}=\langle q_rq_s\rangle$,
$(P_A)_{rs}=\langle p_rp_s\rangle$, and
$(M_A)_{rs}=\frac12\langle q_rp_s+p_sq_r\rangle$,
with $r,s\in A$. The symplectic form is
$J_A=\begin{pmatrix}0&\mathbb I_\ell\\-\mathbb I_\ell&0\end{pmatrix}$,
and the symplectic eigenvalues are defined by
\begin{equation}
\operatorname{Spec}(iJ_A\Gamma_A)
=\{\pm\xi_1,\ldots,\pm\xi_\ell\},
\qquad \xi_k\geq\frac12.
\label{eq:bosonic-symplectic-spectrum}
\end{equation}
For a ground state with $M_A=0$, the eigenvalues of $X_AP_A$ are
$\xi_k^2$. The entropy and capacity are spectral sums over these symplectic eigenvalues,
\begin{align}
S_A&=\sum_{k=1}^{\ell}s(\xi_k),
\qquad
C_A=\sum_{k=1}^{\ell}c(\xi_k),
\label{eq:bosonic-entropy-capacity-spectral-sums}\\
s(\xi)&=
\left(\xi+\frac12\right)\log\left(\xi+\frac12\right)
-\left(\xi-\frac12\right)\log\left(\xi-\frac12\right),
\label{eq:bosonic-entropy-mode-function}\\
c(\xi)&=
\left(\xi^2-\frac14\right)
\left[\log\frac{\xi-1/2}{\xi+1/2}\right]^2.
\label{eq:bosonic-capacity-mode-function}
\end{align}
Both mode functions vanish at $\xi=1/2$. For large $\xi$, the entropy contribution grows logarithmically, whereas the capacity contribution approaches unity. To resolve the spatial distribution of these contributions, we use the Williamson decomposition $\Gamma_A=W^{T}\mathcal DW$, where $W$ is a real symplectic matrix and $\mathcal D=\operatorname{diag}(\xi_1,\ldots,\xi_\ell)\oplus\operatorname{diag}(\xi_1,\ldots,\xi_\ell)$ \cite{Coser:2017,Arias:2023kni}.
The orthogonal factor in the polar decomposition of $W$ is
\begin{equation}
K=W(W^TW)^{-1/2}=(WW^T)^{-1/2}W
=
\begin{pmatrix}
U_K&Y_K\\
Z_K&V_K
\end{pmatrix}.
\label{eq:bosonic-orthogonal-polar-factor}
\end{equation}
In terms of these blocks, the mode participation function $p_k(i)$ (mode participation function for mode $k$ at site $i$) is given by
\begin{equation}
p_k(i)=\frac12\left[
(U_K)_{ki}^2+(Y_K)_{ki}^2
+(Z_K)_{ki}^2+(V_K)_{ki}^2
\right].
\label{eq:bosonic-mode-participation-function}
\end{equation}
These functions are nonnegative and normalized,
$p_k(i)\geq0$ and $\sum_{i=1}^{\ell}p_k(i)=1$.
The contours of the entanglement entropy and the capacity of entanglement are therefore
\begin{equation}
\begin{aligned}
s_A(i)=\sum_{k=1}^{\ell}p_k(i)s(\xi_k),\;\;\;\;\;\;\;\;\;\;\;c_A(i)=\sum_{k=1}^{\ell}p_k(i)c(\xi_k).
\end{aligned}
\label{eq:bosonic-entropy-capacity-contours}
\end{equation}
Their sums over the sites reproduce the corresponding total quantities.

The same construction applies to time-dependent Gaussian states, with the covariance matrix and its Williamson decomposition evaluated at each time. In particular, after a quench the mixed correlator is generally nonzero and must be included. Denoting the restricted field, momentum, and mixed correlators by $X_A(t)$, $P_A(t)$, and $R_A(t)$, respectively, the real, symmetrized covariance matrix is~\cite{Coser:2014gsa,Arias:2023kni}
\begin{equation}
\Gamma_A(t)=
\begin{pmatrix}
X_A(t)&M_A(t)\\
M_A^T(t)&P_A(t)
\end{pmatrix},
\qquad
M_A(t)=\operatorname{Re}R_A(t).
\label{eq:bosonic-time-dependent-covariance-matrix}
\end{equation}
Consequently, the full covariance matrix is required to determine the time-dependent symplectic eigenvalues $\xi_k(t)$, which obey $\xi_k(t)\geq1/2$. The total entropy and capacity follow from the same mode functions as above, with $\xi_k$ replaced by $\xi_k(t)$. The time-dependent mode participation functions $p_k(i;t)$ are obtained from the Williamson transformation of $\Gamma_A(t)$, and the corresponding contours are
\begin{equation}
\begin{aligned}
s_A(i,t)&=\sum_{k=1}^{\ell}p_k(i;t)s(\xi_k(t)),\;\;\;\;\;\;\;\;\;\;\;\;c_A(i,t)&=\sum_{k=1}^{\ell}p_k(i;t)c(\xi_k(t)).
\end{aligned}
\label{eq:bosonic-time-dependent-entropy-capacity-contours}
\end{equation}
Thus, the evolution of a contour reflects both changes in the symplectic eigenvalues and changes in the spatial distribution of the modes through $p_k(i;t)$. In particular, even a spatially uniform quench can produce nonuniform contour profiles because the subsystem boundary distinguishes the endpoints from the interior. Comparing the contour of the entanglement entropy with the contour of the capacity of entanglement consequently reveals how the two quantities distribute their contributions differently within the subsystem~\cite{Arias:2023kni,Coser:2014gsa}.

\subsection{Fermionic Gaussian states}
\label{subsec:fermionic-gaussian-framework}
\label{subsec:fermionic-local-contours}

We now turn to number-conserving fermionic Gaussian states, for which the restricted one-particle correlation matrix plays the role of the covariance matrix in the bosonic construction. Denoting this matrix by $\mathbb C_A$, we diagonalize it as
\begin{equation}
U^\dagger\mathbb C_A U
=
\operatorname{diag}(\xi_1,\xi_2,\ldots),
\qquad 0\leq\xi_k\leq1,
\label{eq:fermionic-correlation-diagonalization}
\end{equation}
where the columns of the unitary matrix $U$ are the normalized eigenvectors. The corresponding single-particle modular energies are
$\varepsilon_k=\log[(1-\xi_k)/\xi_k]$.
The entanglement entropy and capacity are spectral sums,
\begin{align}
S_A
&=-\sum_k\left[
\xi_k\log\xi_k+(1-\xi_k)\log(1-\xi_k)
\right]
=\sum_k s(\xi_k),
\label{eq:fermionic-entanglement-entropy}\\
C_A
&=\sum_k\xi_k(1-\xi_k)
\left[\log\left(\frac{\xi_k}{1-\xi_k}\right)\right]^2
=\sum_k c(\xi_k),
\label{eq:fermionic-capacity-of-entanglement}
\end{align}
where the mode contributions are understood to vanish at $\xi=0,1$ by continuity.
For a two-component fermionic field, the mode participation function is defined by
\begin{equation}
p_k(i)=\sum_{\alpha=1}^{2}
\left|U_{(i,\alpha),k}\right|^2,
\qquad k=1,\ldots,2\ell.
\label{eq:fermionic-mode-participation-function}
\end{equation}
For a single-component fermionic field, this reduces to
$p_k(i)=|U_{ik}|^2$. Since the eigenvectors are normalized, the mode participation functions are nonnegative and satisfy
$\sum_{i=1}^{\ell}p_k(i)=1$.
For the two-component field, the contours of the entanglement entropy and the capacity of entanglement are then
\begin{equation}
\begin{aligned}
s_A(i)=\sum_{k=1}^{2\ell}p_k(i)s(\xi_k),\;\;\;\;\;\;\;\;\;c_A(i)=\sum_{k=1}^{2\ell}p_k(i)c(\xi_k).
\end{aligned}
\label{eq:fermionic-entropy-capacity-contours}
\end{equation}

For a time-dependent fermionic Gaussian state, the same construction applies to the restricted correlation matrix at each time~\cite{Arias:2023kni,Chen:2014}. Its diagonalization,
\begin{equation}
U(t)^\dagger\mathbb C_A(t)U(t)
=
\operatorname{diag}(\xi_1(t),\xi_2(t),\ldots),
\label{eq:fermionic-time-dependent-correlation-diagonalization}
\end{equation}
determines the time-dependent entanglement spectrum. The total entropy and capacity follow from the spectral sums above with $\xi_k$ replaced by $\xi_k(t)$. For the two-component field, the time-dependent contours are
\begin{equation}
s_A(i,t)=\sum_{k=1}^{2\ell}p_k(i;t)s(\xi_k(t)),\qquad c_A(i,t)=\sum_{k=1}^{2\ell}p_k(i;t)c(\xi_k(t)),
\label{eq:fermionic-time-dependent-entropy-capacity-contours}
\end{equation}
where $p_k(i;t)=\sum_{\alpha=1}^{2}\left|U_{(i,\alpha),k}(t)\right|^2$ with $k=1,\ldots,2\ell$. For a single-component field, the mode participation function is instead
$p_k(i;t)=|U_{ik}(t)|^2$. Thus, the time dependence enters through both the eigenvalues and eigenvectors of the restricted correlation matrix, while the contour prescription remains unchanged.

\section{Entanglement contours in Lifshitz theories}\label{sec:lifshitz}

The bosonic and fermionic Lifshitz chains provide two Gaussian realizations of anisotropic dynamics. We first present their ground-state correlation functions and contour profiles, and then study their evolution following global mass quenches. The time-dependent numerical results are compared with the quasiparticle predictions.

\subsection{Bosonic Lifshitz theory} \label{sec:bosonic}
To investigate the spatial distributions of entanglement, we consider a free scalar field in one spatial dimension, with action~\cite{Alexandre:2011kr}
\begin{equation}
	I_b=\frac12\int dt\,dx\,
	\left[
	(\partial_t\phi)^2-(\partial_x^z\phi)^2-m^{2z}\phi^2
	\right].
	\label{eq:bosonic-lifshitz-action}
\end{equation}
Here, $z$ is a positive integer specifying the dynamical exponent, and $m$ is the mass parameter. For $z=1$, the model reduces to the relativistic scalar field. For $z>1$, the order of the spatial derivatives increases, while the equations of motion remain second order in time. We discretize the theory on a one-dimensional chain with unit lattice spacing. Using a finite difference of order $z$, the lattice Hamiltonian is given by \cite{MohammadiMozaffar:2017chk}
\begin{equation}
	\mathcal H_b=\frac12\sum_{n=1}^{N}
	\left[
	p_n^2+m^{2z}q_n^2+
	\left(
	\sum_{j=0}^{z}(-1)^{z+j}
	{z \choose j}q_{n-1+j}
	\right)^2
	\right],
	\label{eq:bosonic-lifshitz-lattice-hamiltonian}
\end{equation}
where $N$ is the total number of sites in the chain. For a periodic chain, a Fourier transformation decomposes the Hamiltonian into independent oscillator modes with dispersion relation
\begin{equation}
	\omega_k=
	\sqrt{m^{2z}+\left(2\sin\frac{k}{2}\right)^{2z}}.
	\label{eq:bosonic-lifshitz-dispersion}
\end{equation}
In the long-wavelength limit with $m=0$, this relation becomes $\omega_k\sim|k|^z$. Changing $z$ therefore modifies both the ground-state correlations and the propagation velocities of the modes after a quench. On the lattice, increasing $z$ also extends the range of direct couplings between oscillators. In the ground state of this Hamiltonian, the symmetrized mixed correlator vanishes, so $M_A=0$ and $\Gamma_A=X_A\oplus P_A$. In the thermodynamic limit, the ground-state correlators follow from the dispersion relation
\begin{equation}
		X_{rs}=\frac{1}{4\pi}\int_{-\pi}^{\pi}
		\frac{e^{ik(r-s)}}{\omega_k}\,dk,\;\;\;\;\;\;\;\;\;\;\;
		P_{rs}=\frac{1}{4\pi}\int_{-\pi}^{\pi}
		\omega_k e^{ik(r-s)}\,dk.
	\label{eq:bosonic-ground-state-correlators}
\end{equation}
The prefactors follow from the oscillator vacuum correlators $\langle q_kq_{-k}\rangle=1/(2\omega_k)$ and $\langle p_kp_{-k}\rangle=\omega_k/2$, together with the Fourier measure $dk/(2\pi)$. For a periodic chain, the massless ground-state limit requires an infrared regulator because of the zero mode. A small mass or another specified regulator must therefore be retained when taking this limit.

\begin{figure}[h!]
	\begin{center}
		\includegraphics[scale=0.6]{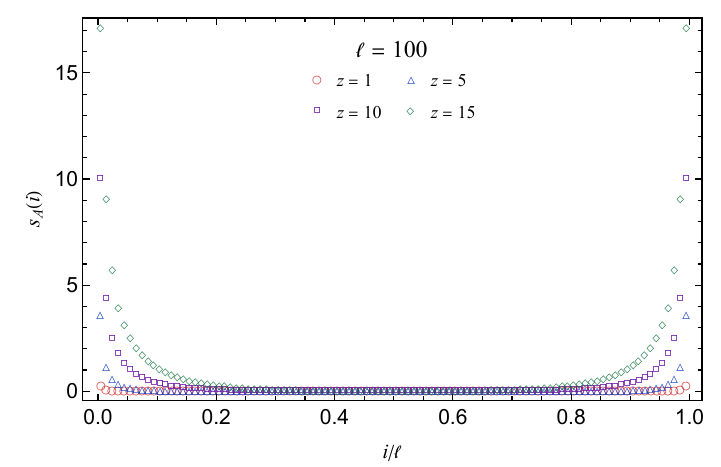}
			\hspace*{0.5cm}
		\includegraphics[scale=0.6]{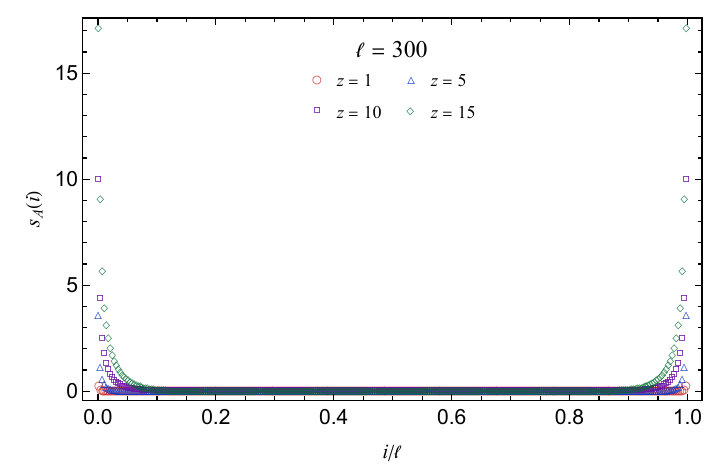}
	\end{center}
	\caption{The contours of the entanglement entropy in the ground state of the bosonic Lifshitz theory for $m = 0.1$.}
	\label{fig:lengthPanelbosonsA}
\end{figure}

\begin{figure}[h!]
	\begin{center}
		\includegraphics[scale=0.6]{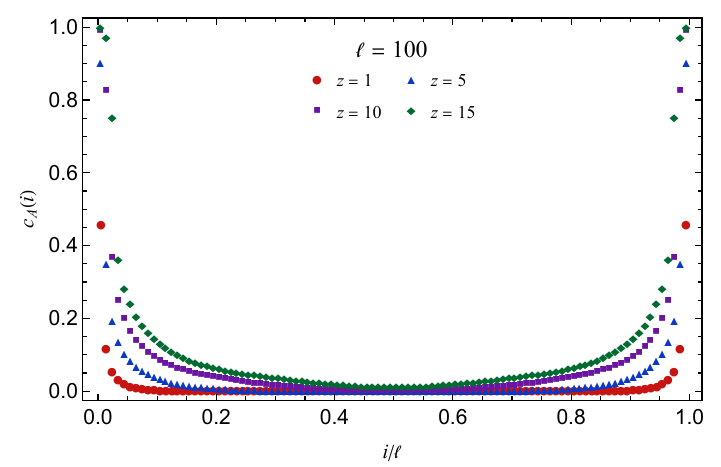}
		\hspace*{0.5cm}
		\includegraphics[scale=0.6]{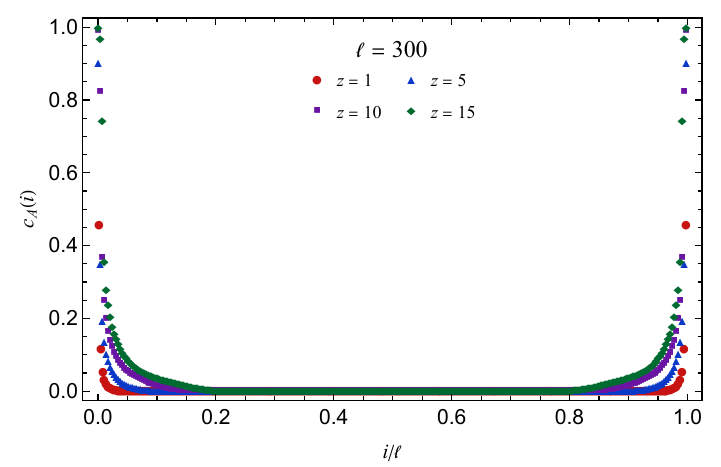}
	\end{center}
	\caption{The contours of the capacity of entanglement in the ground state of the bosonic Lifshitz theory for $m = 0.1$.}
	\label{fig:lengthPanelbosoncA}
\end{figure}

Figures \ref{fig:lengthPanelbosonsA} and \ref{fig:lengthPanelbosoncA} show, respectively, the contours of the entanglement entropy and the capacity of entanglement in this model for several values of the parameters in the massive regime. Both contours attain their largest values near the two boundaries of the interval, which highlights the importance of correlations between the degrees of freedom inside and outside the interval. Moreover, for the larger interval, the central contribution is smaller, and the boundary structure appears narrower in the relative coordinate $i/\ell$. This behavior is consistent with a finite spatial scale of correlations in the massive state.

As the dynamical exponent increases, the contour of the entanglement entropy becomes substantially higher near the boundaries, and its contribution remains appreciable at greater distances from them. The contour of the capacity of entanglement also changes, but its increase in amplitude is more limited than that of the contour of the entanglement entropy. The origin of this difference can be understood in terms of the different weights assigned to bosonic modes. In the Gaussian description, the reduced density matrix decomposes into independent bosonic modes with specified effective occupation numbers. As the occupation number increases, the entropy contribution of each mode can grow without bound, whereas its capacity contribution approaches one. This difference allows entropy to increase more substantially than capacity and is consistent with the behavior observed at larger dynamical exponents.

\begin{figure}[h!]
	\begin{center}
		\includegraphics[scale=0.6]{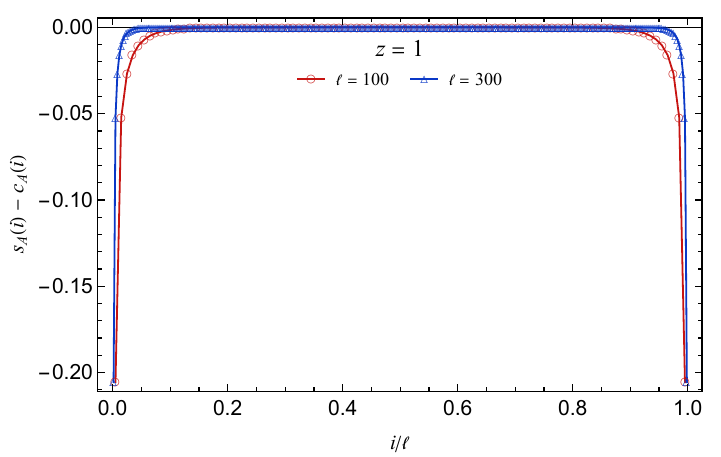}
		\includegraphics[scale=0.6]{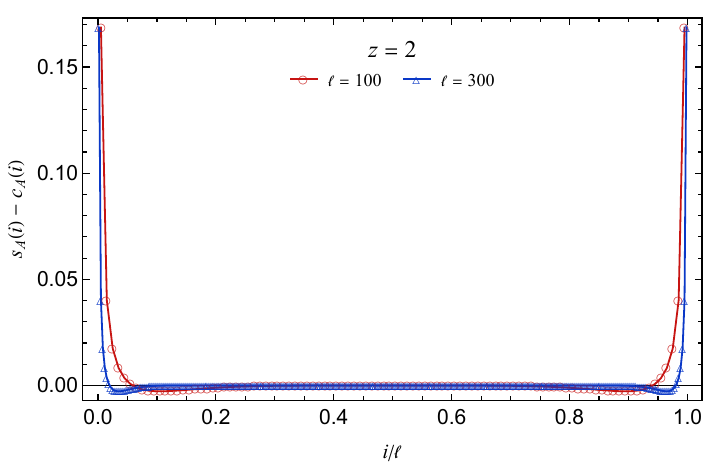}
		\includegraphics[scale=0.6]{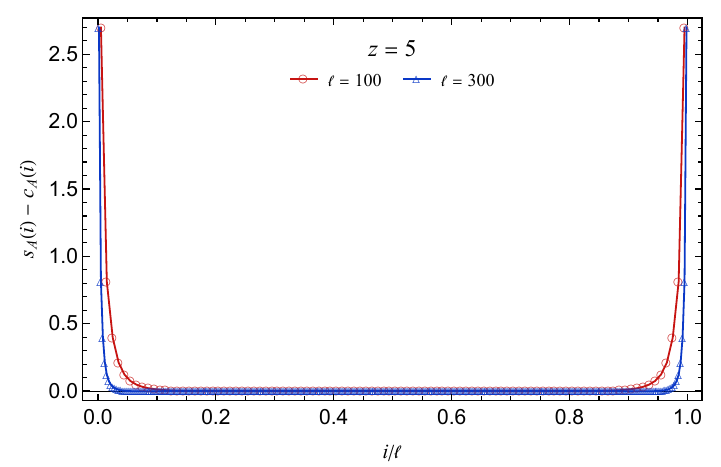}
		\includegraphics[scale=0.6]{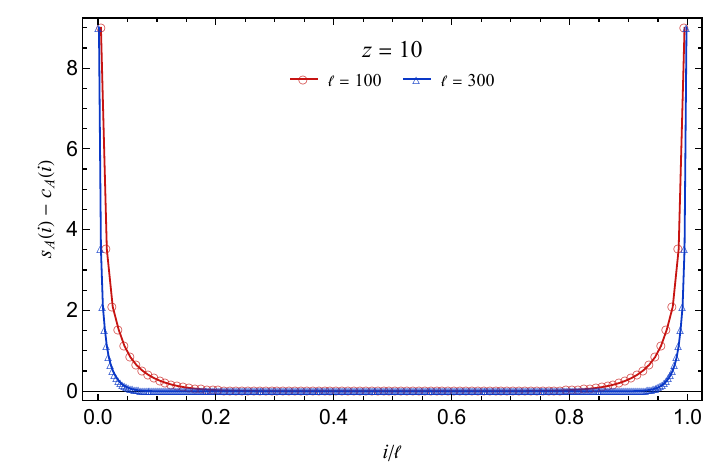}
	\end{center}
	\caption{Difference between the contours of the entanglement entropy and the capacity of entanglement in bosonic Lifshitz theory ($m = 0.1$).}
	\label{fig:differenceboson}
\end{figure}

Figure \ref{fig:differenceboson} shows that the relative ordering of the two contours depends on both the dynamical exponent and the distance from the boundary. For $z=1$, the difference $s_A(i)-c_A(i)$ is negative near the boundaries and approaches zero toward the center. For $z=2$, this difference is positive at the sites closest to the boundary, but changes sign farther away, taking small negative values before approaching zero. For larger values of $z$, the dominant structure consists of positive boundary peaks whose amplitudes increase with the dynamical exponent. Thus, changing the dynamical exponent modifies not only the amplitude and spatial extent of the contours but also their relative ordering.

\begin{figure}[h!]
	\begin{center}
		\includegraphics[scale=0.6]{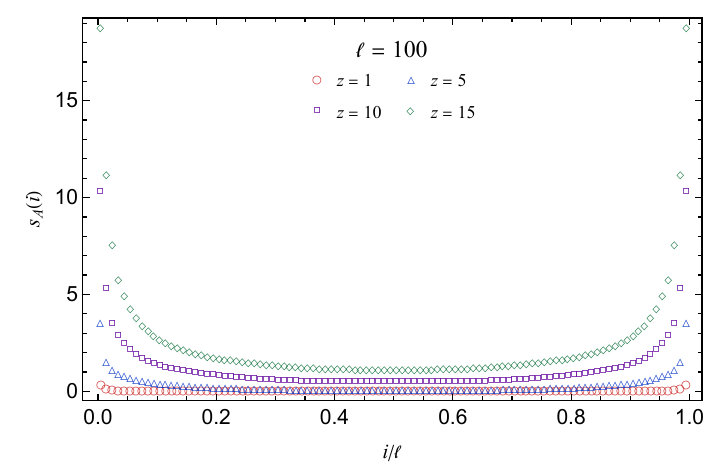}
		\hspace*{0.5cm}
		\includegraphics[scale=0.6]{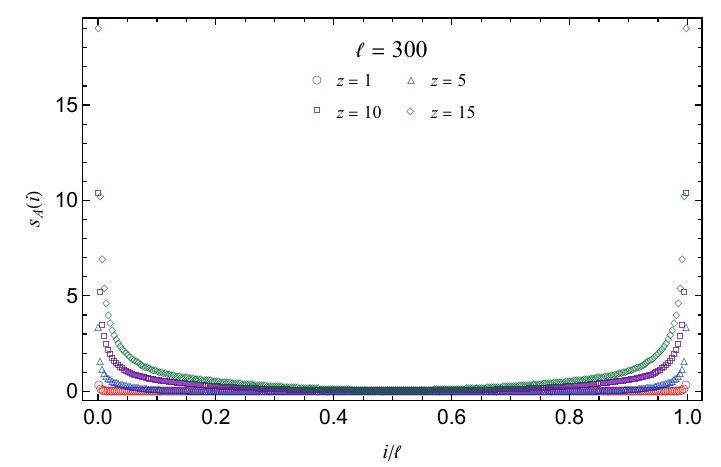}
	\end{center}
	\caption{The contours of the entanglement entropy in the ground state of the bosonic Lifshitz theory for $m = 0.001$.}
	\label{fig:lengthPanelbosonsAsmallM}
\end{figure}

\begin{figure}[h!]
	\begin{center}
		\includegraphics[scale=0.6]{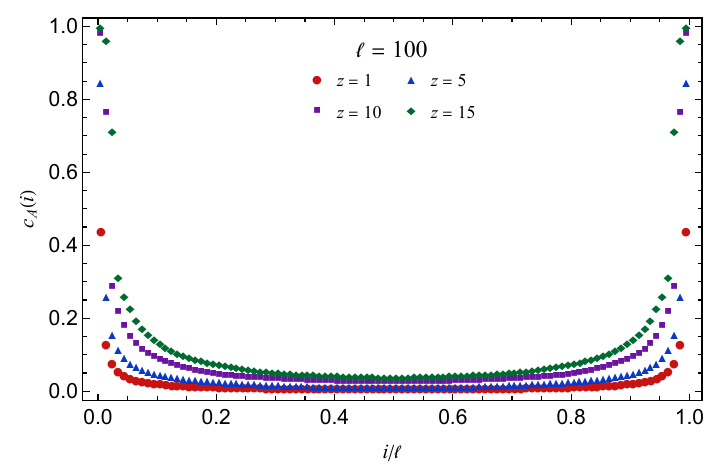}
		\hspace*{0.5cm}
		\includegraphics[scale=0.6]{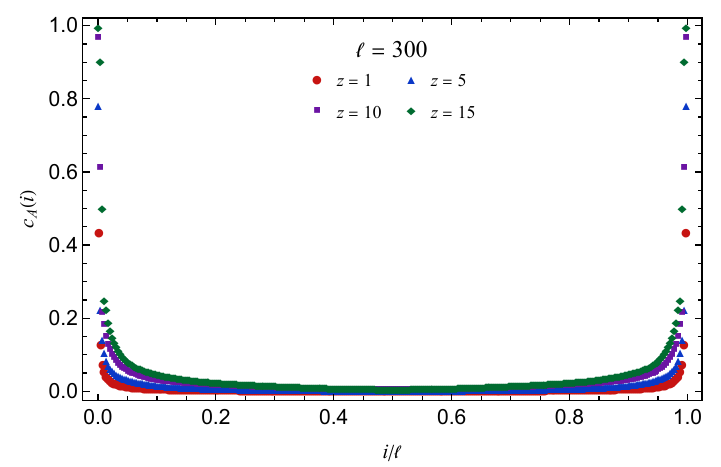}
	\end{center}
	\caption{The contours of the capacity of entanglement in the ground state of the bosonic Lifshitz theory for $m = 0.001$.}
	\label{fig:lengthPanelbosoncAsmallM}
\end{figure}

To examine the effect of reducing the mass on the spatial distribution of entanglement, Figs.~\ref{fig:lengthPanelbosonsAsmallM} and~\ref{fig:lengthPanelbosoncAsmallM} show the contours of the entanglement entropy and the capacity of entanglement for $m=0.001$, subsystem lengths $\ell=100,300$, and dynamical exponents $z=1,5,10,15$. A comparison with Figs.~\ref{fig:lengthPanelbosonsA} and~\ref{fig:lengthPanelbosoncA} shows that the dominant structure, consisting of two maxima near the subsystem boundaries, is preserved, while the contribution from the interior becomes more pronounced, particularly at larger dynamical exponents. Thus, reducing the mass affects both the amplitudes of the contours and the spatial extent of the site contributions.

This behavior can be related to the dispersion relation and the ground-state correlators. According to Eq.~\eqref{eq:bosonic-lifshitz-dispersion}, reducing the mass decreases the frequency gap $\omega_{k=0}=m^z$ and increases the weight of the low-momentum modes in the field correlator, Eq.~\eqref{eq:bosonic-ground-state-correlators}. The more extended contributions observed numerically are consistent with a weaker suppression of correlations over large distances by the mass. Moreover, the dimensionless combination $m\ell$ equals $0.1$ and $0.3$ for the two subsystem lengths considered here, whereas its values for the previous mass were $10$ and $30$, respectively. The new figures therefore probe a regime with a smaller mass relative to the subsystem size. Nevertheless, the mass remains nonzero and continues to provide an infrared regulator, a distinction that is important for a bosonic field with periodic boundary conditions and its sensitivity to the zero mode; see Refs.~\cite{7cg6-m7dn,MohammadiMozaffar:2018vmk}.

In Fig.~\ref{fig:lengthPanelbosonsAsmallM}, increasing $z$ enhances the contour of the entanglement entropy both near the boundaries and in the interior. This feature is more evident for $\ell=100$: at larger dynamical exponents, the central minimum retains an appreciable contribution, and the entropy is not supported only by the sites immediately adjacent to the two boundaries. This observation is consistent with the increasing range of direct couplings in the lattice Hamiltonian as $z$ increases, a feature previously used to interpret the enhancement of entanglement in the bosonic Lifshitz model; see Refs.~\cite{MohammadiMozaffar:2017chk,MohammadiMozaffar:2018vmk}. The present contours reveal the spatial manifestation of this enhancement.

For $\ell=300$, the central contribution is smaller than for $\ell=100$, and the boundary structure appears more compressed along the normalized coordinate $i/\ell$. In interpreting this comparison, it is important to recall that a fixed relative position does not correspond to the same distance from the boundary for different subsystem lengths. In particular, the center of the larger subsystem lies farther from both boundaries. The reduction of the central contour value with increasing length therefore reflects a change in the distribution of contributions within the larger interval; it does not, by itself, imply a decrease or saturation of the total entropy. The total quantity must be determined by summing the contour over all sites.

Figure~\ref{fig:lengthPanelbosoncAsmallM} shows that the capacity is also largest near the two boundaries and that its overall envelope decreases toward the interior. At larger dynamical exponents, appreciable capacity contributions persist farther from the boundaries. This difference is more evident for $\ell=100$ and in comparison with the results for $m=0.1$. However, the increase in the amplitude of the contour of the capacity of entanglement is much more limited than that of the contour of the entanglement entropy. In particular, the capacity contributions at the sites closest to the boundaries approach values of approximately one for large $z$, while the boundary entropy contributions attain much larger values.

This difference is consistent with the mode contribution functions introduced in Eqs.~\eqref{eq:bosonic-entropy-mode-function} and~\eqref{eq:bosonic-capacity-mode-function}: the entropy contribution continues to grow for large symplectic eigenvalues, whereas the capacity contribution approaches one. Consequently, an enhancement of entanglement need not produce proportional increases in the two contours. According to Eq.~\eqref{eq:bosonic-entropy-capacity-contours}, the spatial profile of each contour also depends on the mode participation function. Changes in the amplitudes and spatial extent of the entropy and capacity contributions therefore need not coincide; see Refs.~\cite{Arias:2023kni,7cg6-m7dn}.

\begin{figure}[h!]
	\begin{center}
		\includegraphics[scale=0.6]{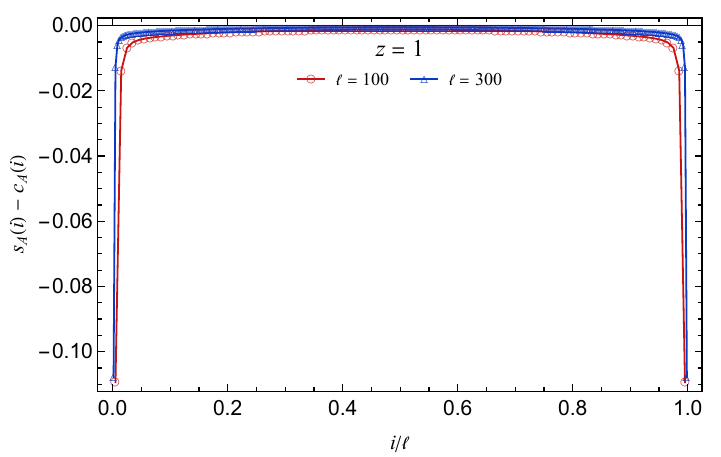}
		\includegraphics[scale=0.6]{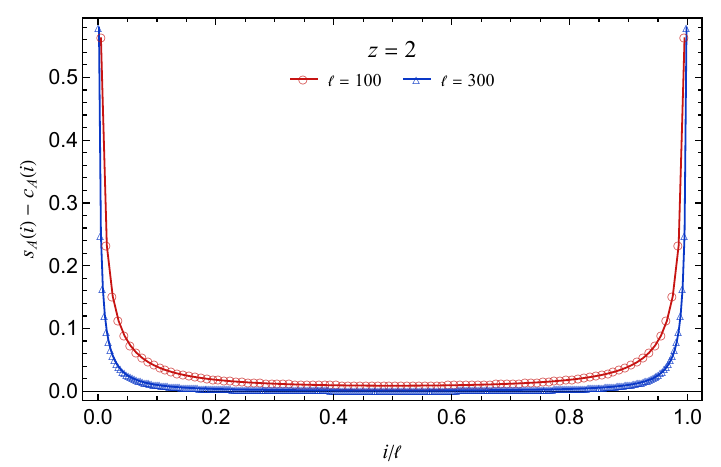}
		\includegraphics[scale=0.6]{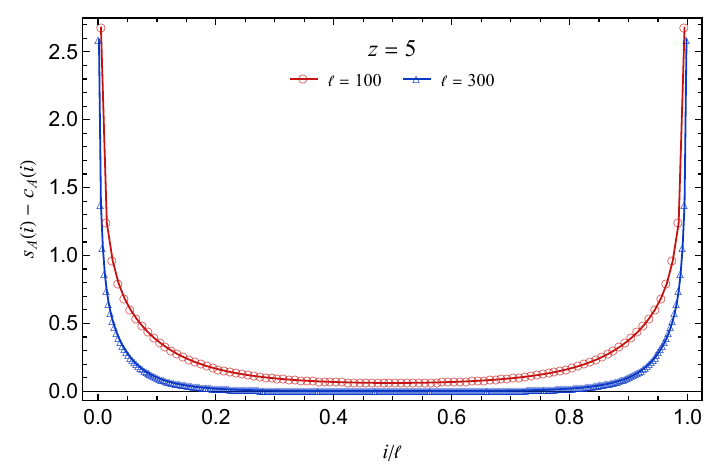}
		\includegraphics[scale=0.6]{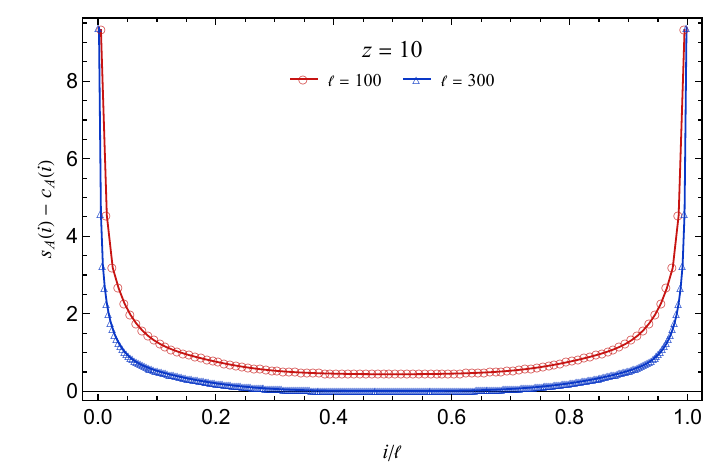}
	\end{center}
	\caption{Difference between the contours of the entanglement entropy and the capacity of entanglement in bosonic Lifshitz theory ($m = 0.001$).}
	\label{fig:differencebosonsmallM}
\end{figure}

Figure~\ref{fig:differencebosonsmallM} makes this distinction more explicit through the difference contour $s_A(i)-c_A(i)$. For $z=1$, the difference is negative at the plotted sites, indicating that the local capacity contribution exceeds the local entropy contribution. Its absolute value is larger near the boundaries and decreases toward the center. Compared with the corresponding panel in Fig.~\ref{fig:differenceboson}, the negative boundary contribution is less pronounced at the smaller mass. Thus, reducing the mass also changes the local separation between the two quantities in this case.

For $z=2$, a more significant difference is observed. In Fig.~\ref{fig:differenceboson}, the positive boundary contributions are followed by a region with small negative values. In Fig.~\ref{fig:differencebosonsmallM}, however, no negative region is discernible, and the difference remains positive at the plotted sites. Within the parameter range examined, reducing the mass can therefore change the local ordering of entropy and capacity. For $z=5$ and $z=10$, the difference is positive and exhibits more pronounced boundary maxima. The persistence of positive contributions in the interior, particularly for $\ell=100$, also shows that the distinction between the two contours is not confined to a few sites adjacent to the boundaries.

The dependence of the sign of the difference on the mass, dynamical exponent, and position can be understood from the spectral representation of the contours in Eq.~\eqref{eq:bosonic-entropy-capacity-contours}. The difference is obtained from a weighted combination of the differences between the entropy and capacity mode contributions. Changes in the symplectic spectrum and the mode participation function can therefore modify the balance between these contributions at different sites. A negative difference does not imply that either contour is negative; it specifies their relative ordering. This dependence on the mass complements the results for the total quantities, which show that the relative magnitude of entropy and capacity in the bosonic Lifshitz model is not determined solely by $z$; see \cite{7cg6-m7dn}.

Figures~\ref{fig:lengthPanelbosonsAsmallM}--\ref{fig:differencebosonsmallM} show that reducing the mass increases the importance of contributions from the interior while preserving the boundary structure. Entropy and capacity reflect this change through different amplitudes and spatial distributions, and the difference contour reveals the sensitivity of their local ordering to the model parameters. However, spatially extended contributions within a finite interval do not, by themselves, establish volume-law scaling. Determining the scaling law requires examining the dependence of the summed contour on the subsystem length.

\subsection{Fermionic Lifshitz theory} \label{sec:fermionic}

We continue our study by computing the contours of the entanglement entropy and the capacity of entanglement for a free fermionic Lifshitz theory in one spatial dimension. The fermionic field is described by a two-component spinor $\Psi(x,t)$, with action \cite{Vasli:2024mrf}
\begin{equation} 
	I_f=\frac{1}{2}\int dt\,dx\,
	\overline{\Psi}\left[
	i\gamma^t\partial_t
	+i\gamma^x\mathcal{T}^{z-1}\partial_x
	-m^z
	\right]\Psi,
	\label{eq:fermionic-lifshitz-action}
\end{equation}
where $\mathcal{T}=\sqrt{-\partial_x\partial^x}$. Despite the modification of the spatial term, the mass dimension of the fermionic field remains $1/2$ and is independent of $z$. In momentum space, the spatial structure of the discretized Hamiltonian is specified by
\begin{eqnarray}\label{eq:fermionic-lattice-momentum-function}
\mathcal{H}_f=\sum_{k \in\mathrm{BZ}}\Psi_k^{\dagger}\left(-\gamma^2 f_z(k)+m^z\gamma^0\right)\Psi_k,\;\;\;\;\;\;\;\;f_z(k)=
	\begin{cases}
		-(\sin k)^z, & z\text{ odd},\\[2pt]
		|\sin k|(\sin k)^{z-1}, & z\text{ even},
	\end{cases}
\end{eqnarray}
Here, the sum runs over the lattice momenta in the Brillouin zone, and the single-particle energy is $\omega_k=\sqrt{m^{2z}+f_z(k)^2}$.

We take the subsystem $A$ to be a contiguous interval containing $\ell$ sites of the chain. Since the fermionic Hamiltonian is quadratic, its ground state is Gaussian. All the necessary information for determining the reduced density matrix of the subsystem is contained in the two-point correlation matrix which is given by
\begin{equation}
	\mathbb{C}_{rs}
	\equiv\left\langle\Psi_r^\dagger\Psi_s\right\rangle
	=\frac{\delta_{rs}}{2}\mathbb{I}_{2\times2}
	-\frac{1}{4\pi}\int_{-\pi}^{\pi}\frac{dk}{\omega_k}
	\begin{pmatrix}
		f_z(k)&m^z\\
		m^z&-f_z(k)
	\end{pmatrix}
	e^{i(r-s)k},
	\label{eq:fermionic-ground-state-correlation-matrix}
\end{equation}
where $r$ and $s$ label lattice sites, and the $2\times2$ matrix describes the internal structure of the fermionic spinor.

\begin{figure}[h!]
	\begin{center}
		\includegraphics[scale=0.6]{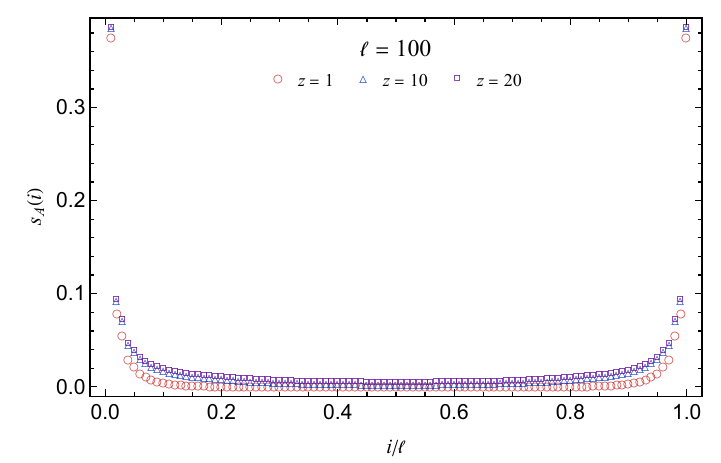}
		\hspace*{0.5cm}
		\includegraphics[scale=0.6]{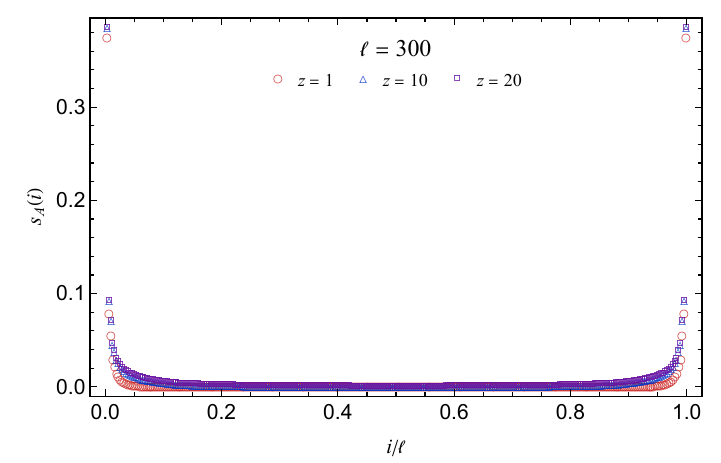}
	\end{center}
	\caption{The contours of the entanglement entropy in the ground state of the fermionic Lifshitz theory for $m = 0.1$.}
	\label{fig:lengthPanelfermionsA}
\end{figure}

\begin{figure}[h!]
	\begin{center}
		\includegraphics[scale=0.6]{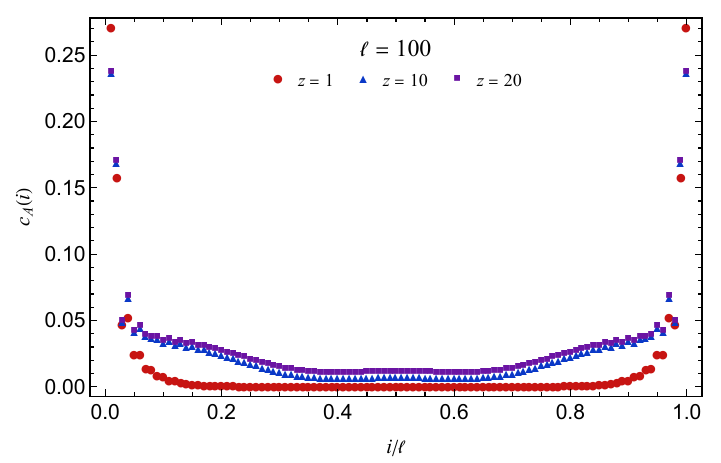}
		\hspace*{0.5cm}
		\includegraphics[scale=0.6]{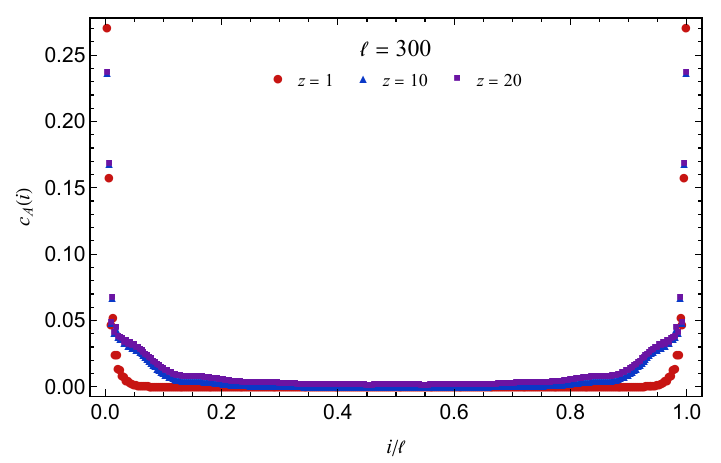}
	\end{center}
	\caption{The contours of the capacity of entanglement in the ground state of the fermionic Lifshitz theory for $m = 0.1$.}
	\label{fig:lengthPanelfermioncA}
\end{figure}

Figures \ref{fig:lengthPanelfermionsA} and \ref{fig:lengthPanelfermioncA} show the contours of the entanglement entropy and the capacity of entanglement, respectively, in the ground state of the fermionic Lifshitz theory for several values of the parameters in the massive regime. The qualitative features of these contours are similar to the bosonic case. For $z=1$, the contour contributions decay more rapidly, and the central region contributes negligibly. In contrast, for larger values of $z$, nonzero contributions remain visible over a larger portion of the interval. Comparing the two lengths also shows that, in the larger subsystem, the central contribution is smaller, and the boundary structure appears narrower in the relative coordinate $i/\ell$. The spatial broadening of the contours is consistent with changes in the ground-state correlations. In the discretization employed here, the ratio of the magnitude of the kinetic component of the Hamiltonian to the energy of each mode is
\begin{equation}
\frac{|f_z(k)|}{\omega_k}
=
\frac{1}{\sqrt{1+\left(m/|\sin k|\right)^{2z}}}.
\end{equation}
As $z$ increases, this ratio approaches zero for $|\sin k|<m$ and one for $|\sin k|>m$, while its value at $|\sin k|=m$ is $1/\sqrt{2}$. Consequently, the transition between the two momentum regions becomes sharper. Such a structure can generate Fourier components with a greater spatial extent and is consistent with the slower spatial decay of the contours. The proximity of the $z=10$ and $z=20$ curves, particularly for the contour of the entanglement entropy, indicates that the changes between these two exponents are more limited than their differences from the $z=1$ case.
Nevertheless, increasing the dynamical exponent does not increase the contour uniformly at every position. For example, in Fig.~\ref{fig:lengthPanelfermioncA}, the contour of the capacity of entanglement is larger for $z=1$ at the site closest to the boundary, whereas farther from the boundary, the $z=10,20$ contours have larger values over a more extended region.
Our numerical results show that entropy and capacity have different spatial distributions. This difference arises from their distinct spectral weights. As follows from the previously defined mode functions $s(\xi_k)$ and $c(\xi_k)$, the entropy contribution is maximal at $\xi_k=1/2$, whereas the capacity contribution vanishes. Conversely, for some eigenvalues farther from $1/2$, the capacity contribution can exceed the entropy contribution. Both contributions vanish in the limits $\xi_k\to0,1$. Thus, capacity does not simply follow the magnitude of entropy and has a different sensitivity to the spectrum of the reduced density matrix.

\begin{figure}[h!]
	\begin{center}
		\includegraphics[scale=0.4]{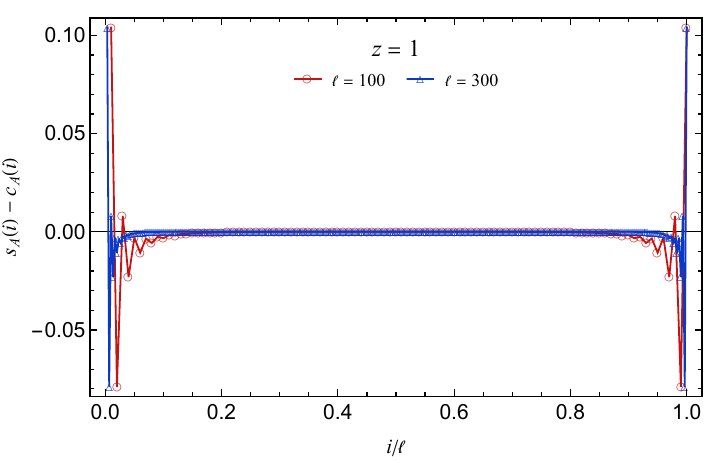}
		\includegraphics[scale=0.4]{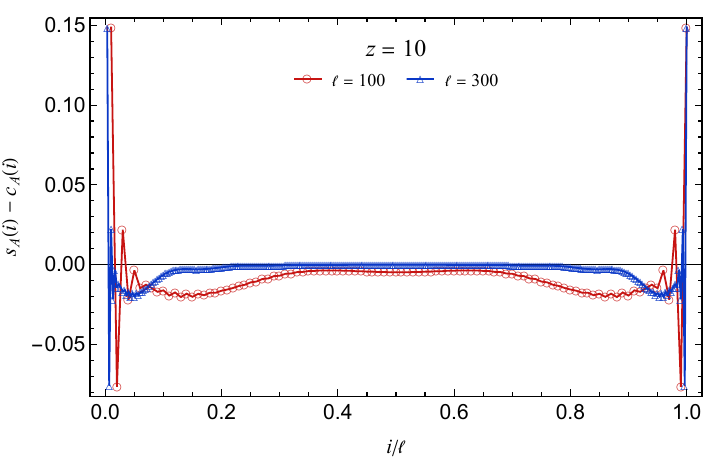}
		\includegraphics[scale=0.4]{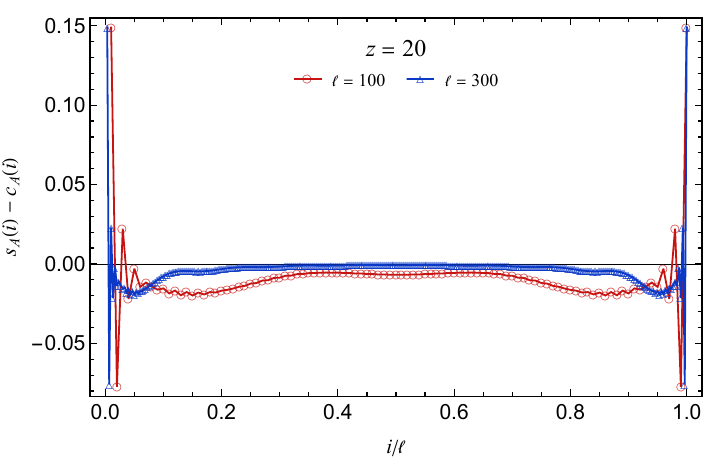}
	\end{center}
	\caption{Difference between the contours of the entanglement entropy and the capacity of entanglement in the fermionic Lifshitz theory.}
	\label{fig:differencefermion}
\end{figure}

This distinction becomes more apparent in Fig. \ref{fig:differencefermion}, which shows the difference $s_A(i)-c_A(i)$. Positive peaks occur at the sites closest to the boundaries, followed by negative regions. For $z=1$, the appreciable structure of the difference is concentrated mainly near the boundaries, whereas for larger values of $z$, the negative regions extend over a larger portion of the subsystem. Since each contour is a sum of contributions from different modes weighted by their mode participation functions, the sign of the difference specifies the net balance of these contributions. A positive value indicates a larger entropy contribution, while a negative value indicates a larger capacity contribution at that position. This observation is consistent with the different spectral weights of the two quantities, but does not, by itself, identify which eigenvalues or modes dominate.

\subsection{Global mass quenches}
\label{subsec:global-mass-quenches}

We consider a sudden global mass quench in which the system is initially prepared in the ground state $|\psi_0\rangle$ of a pre-quench Hamiltonian $H_0$, with $m_0>0$. At $t=0$, the mass is changed uniformly from $m_0$ to $m$, while the dynamical exponent $z$ is kept fixed. The state is unchanged at the instant of the quench but subsequently evolves unitarily under the post-quench Hamiltonian $H$
\begin{equation}
|\psi(t)\rangle=e^{-iHt}|\psi_0\rangle,
\qquad t>0.
\label{eq:post-quench-state}
\end{equation}
Since the evolution is unitary, the full system remains in a pure state; changes in the entanglement of a spatial subsystem therefore reflect changes in its correlations with the complement, rather than entropy production in the isolated system as a whole~\cite{Cotler:2016acd,Coser:2014gsa}. We apply this common protocol to the bosonic and fermionic Lifshitz theories, treating their time-dependent correlation functions separately below.

\subsubsection{Bosonic mass quench}
\label{sec:quenchboson}

For the bosonic chain, the initial and final mode frequencies are
\begin{equation}
\omega_{0,k}
=\sqrt{m_0^{2z}
+\left(2\sin\frac{k}{2}\right)^{2z}},\;\;\;\;\;\;\;\;\;\;\;\;
\omega_k
=\sqrt{m^{2z}
+\left(2\sin\frac{k}{2}\right)^{2z}}.
\label{eq:bosonic-quench-frequencies}
\end{equation}
The initial frequencies characterize the fluctuations of the pre-quench ground state, while the final frequencies govern their subsequent evolution. Their mismatch determines the excitation of the post-quench modes. The dynamical exponent affects both this mismatch and the dispersion relation. In particular, for a quench to $m=0$, the low-momentum dispersion behaves as $\omega_k\sim |k|^z$, so the group velocity vanishes as $k\to0$ for $z>1$. These slow infrared modes play an important role in the late-time approach to saturation~\cite{MohammadiMozaffar:2018vmk}.

Since the Hamiltonian is quadratic, Gaussianity is preserved throughout the evolution. The reduced state and its entanglement properties are therefore determined by the time-dependent field, momentum, and mixed two-point correlators~\cite{Coser:2014gsa,Arias:2023kni}:
\begin{equation}
\begin{aligned}
X_{rs}(t)&\equiv
\langle\psi_0|q_r(t)q_s(t)|\psi_0\rangle,\\
P_{rs}(t)&\equiv
\langle\psi_0|p_r(t)p_s(t)|\psi_0\rangle,\\
R_{rs}(t)&\equiv
\langle\psi_0|q_r(t)p_s(t)|\psi_0\rangle.
\end{aligned}
\label{eq:bosonic-quench-correlator-definitions}
\end{equation}
The correlators $X(t)$ and $P(t)$ describe field and momentum fluctuations, respectively, while $R(t)$ encodes their mixed correlations. Translation invariance implies that they depend only on $r-s$. In the thermodynamic limit, they take the form~\cite{Coser:2014gsa,MohammadiMozaffar:2018vmk}
\begin{equation}
\begin{aligned}
X_{rs}(t)
&=\frac{1}{4\pi}\int_{-\pi}^{\pi}
\mathbb X_k(t)\cos(k(r-s))\,dk,\\
P_{rs}(t)
&=\frac{1}{4\pi}\int_{-\pi}^{\pi}
\mathbb P_k(t)\cos(k(r-s))\,dk,\\
R_{rs}(t)
&=\frac{i}{2}\delta_{rs}
-\frac{1}{4\pi}\int_{-\pi}^{\pi}
\mathbb R_k(t)\cos(k(r-s))\,dk,
\end{aligned}
\label{eq:bosonic-time-dependent-real-space-correlators}
\end{equation}
where the time dependence is contained in the momentum-space kernels
\begin{equation}
\begin{aligned}
\mathbb X_k(t)
&=\frac{1}{\omega_k}\left[
\frac{\omega_k}{\omega_{0,k}}
\cos^2(\omega_k t)
+\frac{\omega_{0,k}}{\omega_k}
\sin^2(\omega_k t)
\right],\\
\mathbb P_k(t)
&=\omega_k\left[
\frac{\omega_k}{\omega_{0,k}}
\sin^2(\omega_k t)
+\frac{\omega_{0,k}}{\omega_k}
\cos^2(\omega_k t)
\right],\\
\mathbb R_k(t)
&=\left(
\frac{\omega_k}{\omega_{0,k}}
-\frac{\omega_{0,k}}{\omega_k}
\right)
\sin(\omega_k t)\cos(\omega_k t).
\end{aligned}
\label{eq:bosonic-time-dependent-fourier-kernels}
\end{equation}
Here the oscillator mass is set to unity. The ratios of the initial and final frequencies encode the mismatch between the initial fluctuations and the post-quench dynamics, while the trigonometric factors describe their evolution in phase space.

For a quench to $m=0$, the expressions at $k=0$ are understood through their continuous limits. Although the final frequency vanishes at this momentum, the kernels remain finite at any finite time because the small-frequency trigonometric factors compensate the inverse powers of $\omega_k$. The resulting polynomial time dependence is the zero-frequency limit of the oscillator evolution, in which the momentum remains constant while the field evolves. This regularity permits a quench to $m=0$ without identifying the evolving state with the massless ground state. It does not, however, imply rapid late-time saturation, since slow infrared modes remain relevant to the dynamics~\cite{Coser:2014gsa,MohammadiMozaffar:2018vmk}.

The correlators restricted to the subsystem determine the time-dependent covariance matrix defined in Eq.~\eqref{eq:bosonic-time-dependent-covariance-matrix}. Since the mixed covariance is generally nonzero, the full matrix must be retained. Its symplectic eigenvalues and the associated mode participation functions determine the contours of the entanglement entropy and the capacity of entanglement through Eq.~\eqref{eq:bosonic-time-dependent-entropy-capacity-contours}. Thus, the general framework of Sec.~\ref{sec:gaussian-framework} reduces the problem to evaluating the model-dependent and time-dependent correlators.

\begin{figure}[h!]
\begin{center}
\includegraphics[scale=0.4]{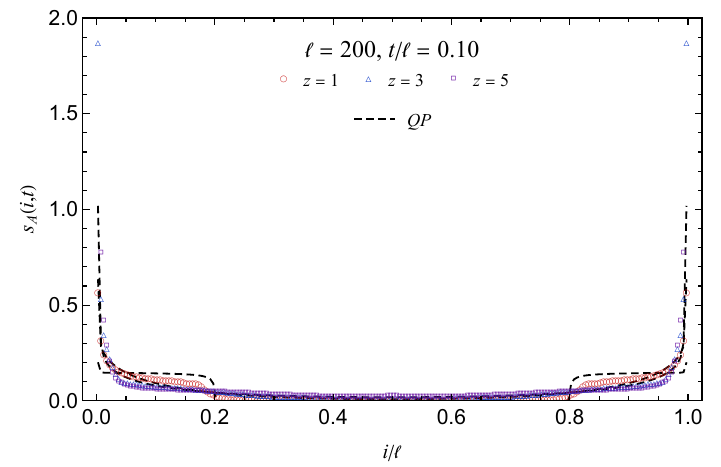}
\includegraphics[scale=0.4]{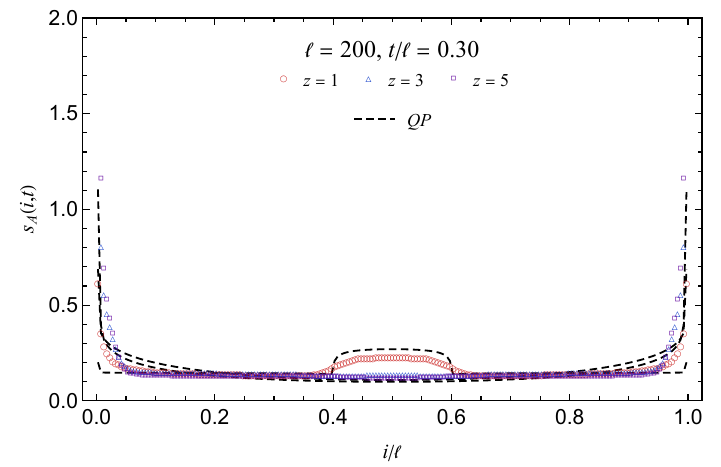}
\includegraphics[scale=0.4]{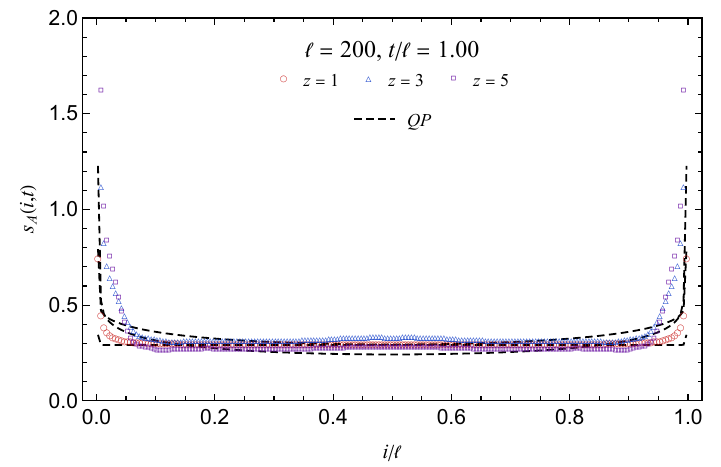}
\end{center}
\caption{Evolution of the contour of the entanglement entropy in the bosonic Lifshitz chain for several values of the parameters. Dashed curves represent the quasi-particle picture.}
\label{fig:comparisonbosonquenchsA}
\end{figure}

\begin{figure}[h!]
\begin{center}
\includegraphics[scale=0.4]{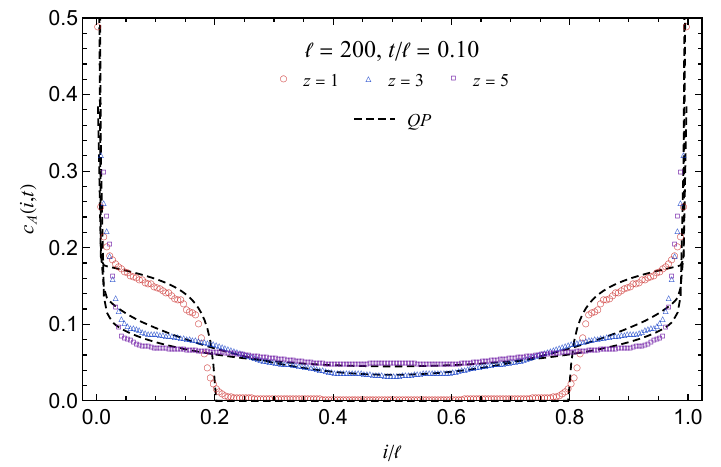}
\includegraphics[scale=0.4]{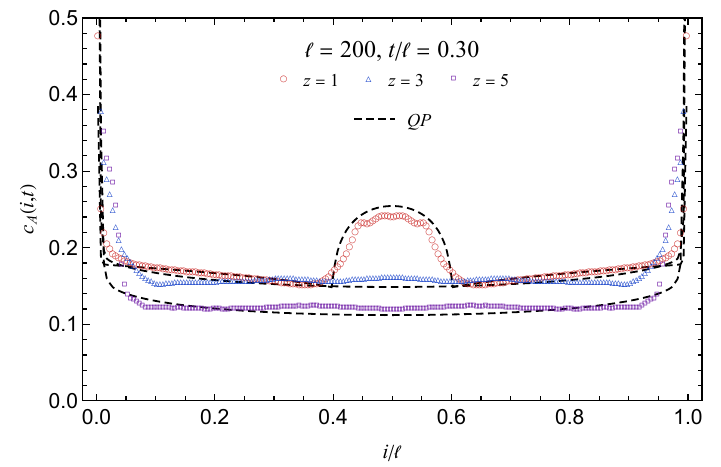}
\includegraphics[scale=0.4]{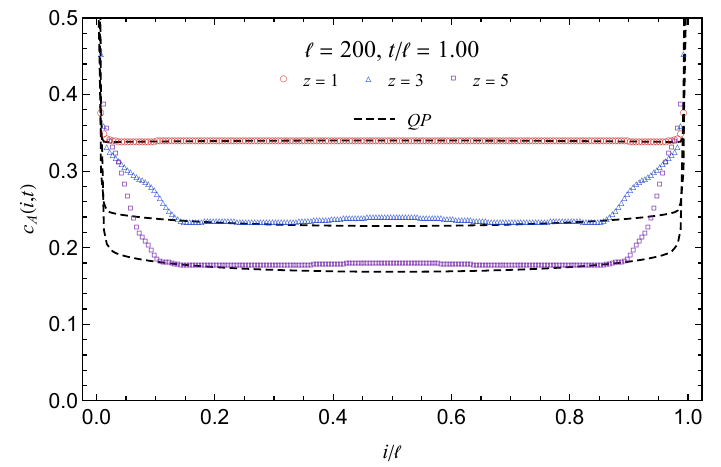}
\end{center}
\caption{Evolution of the contour of the capacity of entanglement in the bosonic Lifshitz chain for several values of the parameters. Dashed curves represent the quasi-particle picture.}
\label{fig:comparisonbosonquenchcA}
\end{figure}

Figures~\ref{fig:comparisonbosonquenchsA} and~\ref{fig:comparisonbosonquenchcA} show the evolution of the contours of the entanglement entropy and the capacity of entanglement, respectively, following a critical quench from $m_0=1$ to $m=0$. We consider a subsystem of length $\ell=200$, dynamical exponents $z=1,3,5$, and times $t/\ell=0.10,0.30,1$. The numerical contours are obtained from the time-dependent correlators using the construction introduced in Sec.~\ref{sec:gaussian-framework}. For comparison, we also show the quasi-particle picture as dashed curves. In this description, the quench produces correlated pairs with opposite momenta, and pairs whose members lie on opposite sides of the subsystem boundary contribute to its entanglement~\cite{Calabrese:2005in,Alba:2017ekd,Alba:2017lvc}. We use the contour formulation of \cite{Arias:2023kni}, with the dispersion relation and mode weights appropriate to the Lifshitz model~\cite{7cg6-m7dn}.

At the earliest time shown, both contours are enhanced near the two endpoints of the interval, while the central region contributes comparatively little. This boundary-dominated structure is particularly pronounced for the capacity at $z=1$, for which the central contribution is approximately zero. A small but nonzero interior contribution is visible for $z=3$ and $z=5$. At the intermediate time, $t/\ell=0.30$, the contours develop more pronounced interior structures. For $z=1$, both exhibit a local enhancement around the center, whereas this feature is less pronounced at larger values of $z$. In the quasi-particle picture, the separation of a correlated pair is $2|v_g(k)|t$; contributions associated with the two boundaries can therefore overlap in the central region~\cite{Arias:2023kni}. The observed central enhancement is consistent with this mechanism, although its precise shape and magnitude also depend on the weights of the contributing modes.

The dependence on the dynamical exponent can be understood from the corresponding group-velocity distribution. For the critical bosonic quench, the low-momentum dispersion behaves as $\omega_k\simeq |k|^z$, so the group velocity decreases towards zero as $k\to0$ for $z>1$. At the same time, modes with intermediate momenta can propagate more rapidly. Changing $z$ therefore modifies not only the maximum velocity but also the distribution of velocities among the contributing modes. The persistence of slow modes is important for the late-time approach to saturation and prevents the dynamics from being characterized solely by the fastest modes~\cite{MohammadiMozaffar:2018vmk}.

At $t/\ell=1$, both contours are approximately flat over a substantial portion of the interior, while the boundary enhancement remains visible. Their dependence on $z$, however, is different. The interior entropy contribution is slightly larger for $z=3$ than for $z=1$ and decreases for $z=5$. By contrast, the interior capacity contribution decreases as $z$ increases from $1$ to $3$ and then to $5$. Thus, changing the dynamical exponent does not simply rescale the two contours by a common factor. This behavior reflects the simultaneous changes in the dispersion relation, propagation velocities, and post-quench occupations, to which entropy and capacity assign different weights~\cite{7cg6-m7dn}.

The dashed curves capture important features of the overall contour evolution, including the extension of contributions into the interval and the formation of approximately flat interior regions. The agreement, however, is not uniform: visible discrepancies remain near the boundaries, around rapid variations in the profiles, and in the heights of some contours of the entanglement entropy. The comparison therefore supports the qualitative quasi-particle interpretation without implying exact pointwise agreement. Moreover, the approximate spatial flatness of the profiles at the latest time shown does not by itself establish temporal saturation; the latter requires examining the evolution at longer times.

\subsubsection{Fermionic mass quench}
\label{sec:quenchfermion}

For the fermionic theory, we express the momentum-space field in terms of the spinor
\begin{equation}
\Psi_k=\begin{pmatrix}u_k\\d_k\end{pmatrix}.
\label{eq:fermionic-momentum-space-spinor}
\end{equation}
We also introduce the momentum-dependent angles
\begin{equation}
\sin\theta=\frac{m^z}{\omega_k},
\qquad
\sin\theta_0=\frac{m_0^z}{\omega_{0,k}},
\label{eq:fermionic-quench-angles}
\end{equation}
where $\omega_{0,k}$ is obtained from the dispersion relation by replacing $m$ with $m_0$. The difference between $\theta_0$ and $\theta$ characterizes the change in the fermionic modes induced by the quench. The components of the time-dependent correlation matrix are
\begin{equation}
\begin{aligned}
\left\langle u_r^\dagger u_s\right\rangle
&=\frac{\delta_{rs}}{2}
-\frac{1}{4\pi}\int_{-\pi}^{\pi}
\Bigl[\cos\theta_0
+\sin(\theta_0-\theta)\sin\theta
\bigl(1-\cos(2\omega_k t)\bigr)\Bigr]
 e^{i(r-s)k}\,dk,\\[5pt]
\left\langle u_r^\dagger d_s\right\rangle
&=\frac{1}{4\pi}\int_{-\pi}^{\pi}
\Bigl[-\sin\theta_0
+\sin(\theta_0-\theta)
\Bigl(\cos\theta\bigl(1-\cos(2\omega_k t)\bigr)
-i\sin(2\omega_k t)\Bigr)\Bigr]
 e^{i(r-s)k}\,dk,\\[5pt]
\left\langle d_r^\dagger u_s\right\rangle
&=\frac{1}{4\pi}\int_{-\pi}^{\pi}
\Bigl[-\sin\theta_0
+\sin(\theta_0-\theta)
\Bigl(\cos\theta\bigl(1-\cos(2\omega_k t)\bigr)
+i\sin(2\omega_k t)\Bigr)\Bigr]
 e^{i(r-s)k}\,dk,\\[5pt]
\left\langle d_r^\dagger d_s\right\rangle
&=\frac{\delta_{rs}}{2}
+\frac{1}{4\pi}\int_{-\pi}^{\pi}
\Bigl[\cos\theta_0
+\sin(\theta_0-\theta)\sin\theta
\bigl(1-\cos(2\omega_k t)\bigr)\Bigr]
 e^{i(r-s)k}\,dk.
\end{aligned}
\label{eq:fermionic-time-dependent-correlators}
\end{equation}
The time dependence enters through the oscillatory factors $\cos(2\omega_k t)$ and $\sin(2\omega_k t)$. Since each momentum mode evolves with its own frequency, the full dynamics results from the superposition of modes with different frequencies. At each time, the restricted correlation matrix is diagonalized, and its eigenvalues and eigenvectors are inserted into the general fermionic contour construction in Eqs.~\eqref{eq:fermionic-time-dependent-correlation-diagonalization}--\eqref{eq:fermionic-time-dependent-entropy-capacity-contours}. This determines the entropy, capacity, and their spatial distributions.

\begin{figure}[h!]
\begin{center}
\includegraphics[scale=0.4]{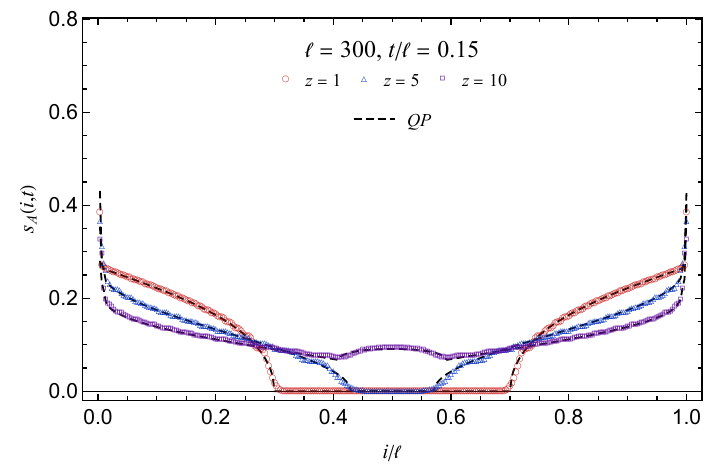}
\includegraphics[scale=0.4]{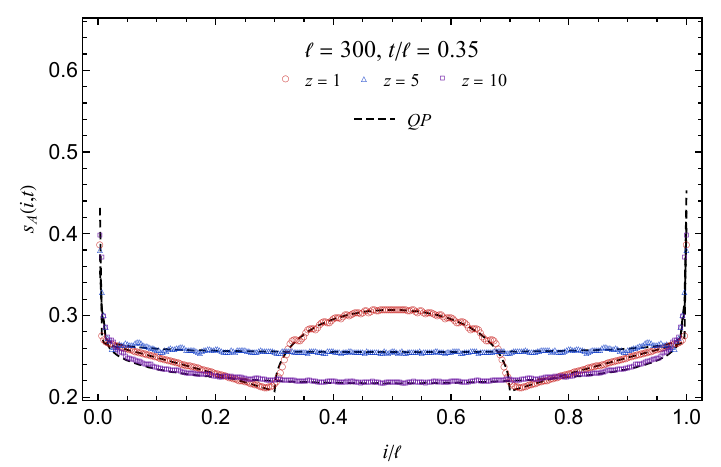}
\includegraphics[scale=0.4]{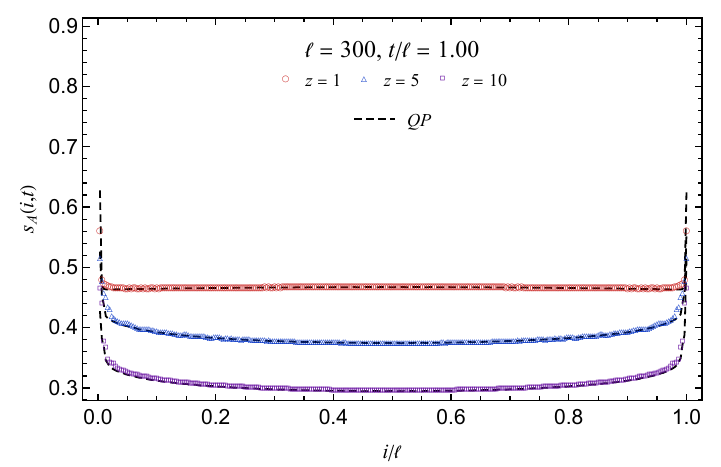}
\end{center}
\caption{Evolution of the contour of the entanglement entropy in the fermionic Lifshitz chain for several values of the parameters. Dashed curves represent the quasi-particle picture.}
\label{fig:ComparisonfermionsA}
\end{figure}

\begin{figure}[h!]
\begin{center}
\includegraphics[scale=0.4]{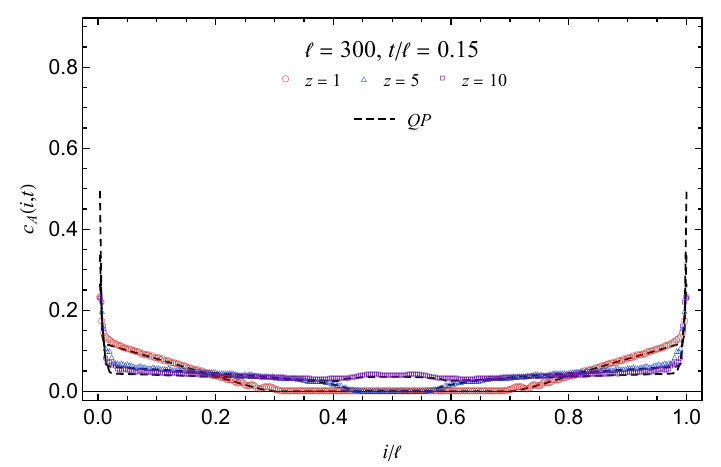}
\includegraphics[scale=0.4]{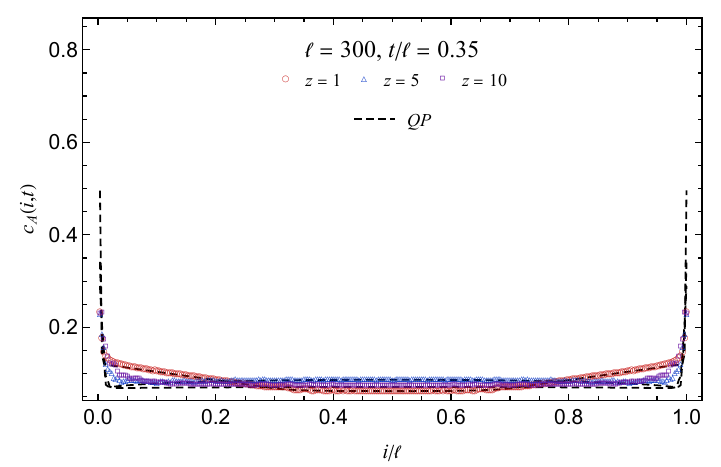}
\includegraphics[scale=0.4]{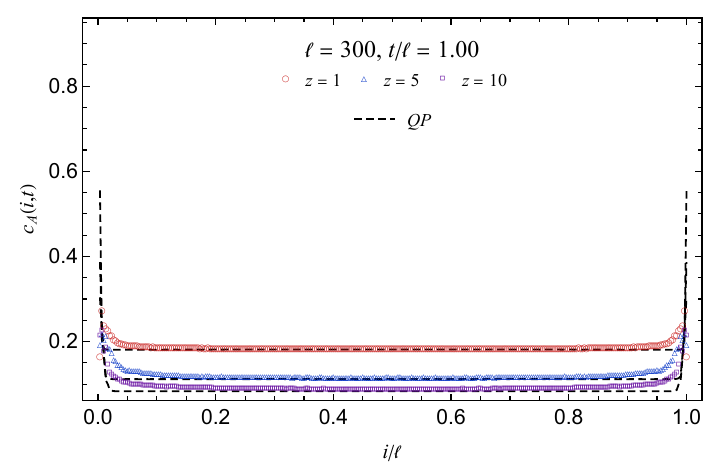}
\end{center}
\caption{Evolution of the contour of the capacity of entanglement in the fermionic Lifshitz chain for several values of the parameters. Dashed curves represent the quasi-particle picture.}
\label{fig:ComparisonfermioncA}
\end{figure}

\begin{figure}[h!]
\begin{center}
\includegraphics[scale=0.4]{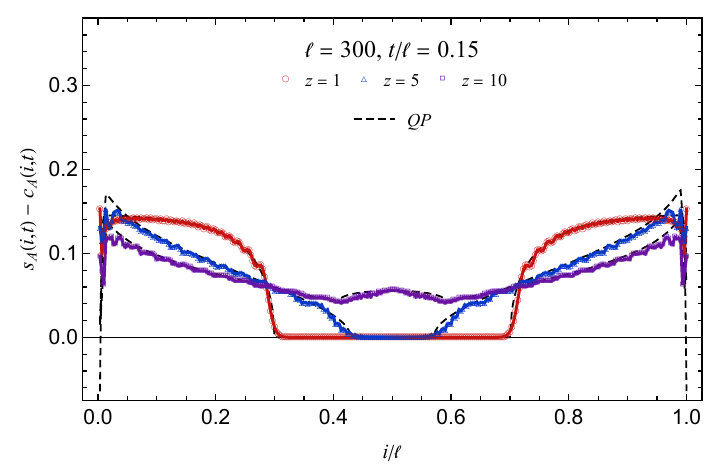}
\includegraphics[scale=0.4]{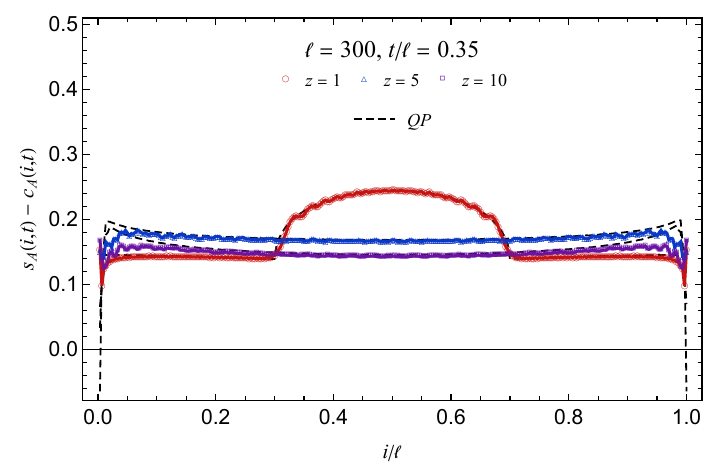}
\includegraphics[scale=0.4]{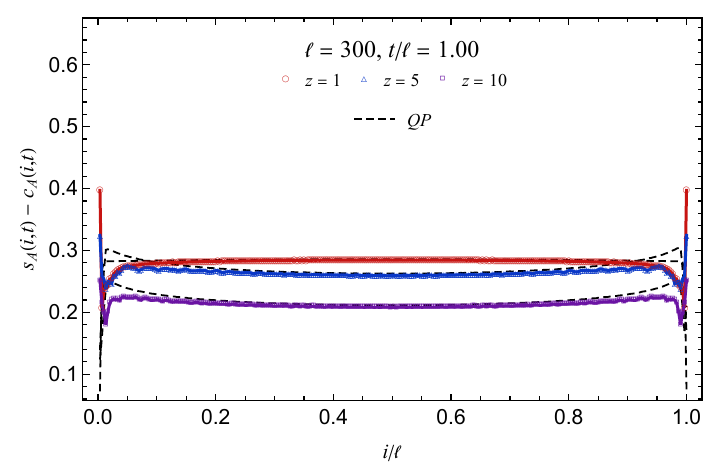}
\end{center}
\caption{Difference between the contours of the entanglement entropy and the capacity of entanglement in the fermionic Lifshitz chain. Dashed curves represent the quasi-particle picture.}
\label{fig:ComparisonDifferencefermion}
\end{figure}

Figures~\ref{fig:ComparisonfermionsA}--\ref{fig:ComparisonDifferencefermion} show the evolution of the contour of the entanglement entropy, of the contour of the capacity of entanglement, and their difference, respectively, following a critical quench from $m_0=1$ to $m=0$. We consider a subsystem of length $\ell=300$, dynamical exponents $z=1,5,10$, and times $t/\ell=0.15,0.35,1$. The numerical contours are obtained from the time-dependent correlation matrix using the fermionic construction introduced in Sec.~\ref{sec:gaussian-framework}. The dashed curves represent the corresponding quasi-particle picture, obtained using the formulation of \cite{Arias:2023kni} with the fermionic dispersion relation and mode weights~\cite{7cg6-m7dn}.

To interpret the dependence on the dynamical exponent, we consider the group velocity for the critical quench~\cite{7cg6-m7dn}:
\begin{equation}
\omega_k=|\sin k|^z,
\qquad
|v_g(k)|
=\left|\frac{\partial\omega_k}{\partial k}\right|
=z|\sin k|^{z-1}|\cos k|.
\label{eq:fermionic-critical-quench-group-velocity}
\end{equation}
Near a gapless point, writing $q$ for the momentum measured from that point, the group velocity behaves as $|v_g|\simeq z|q|^{z-1}$. It therefore remains finite for $z=1$ but vanishes for $z>1$. On the other hand, increasing $z$ can enhance the maximum velocity of modes at intermediate momenta~\cite{7cg6-m7dn}. Thus, the presence of slow infrared modes is compatible with the earlier arrival of contributions from some faster modes in the central region. The contour profiles depend on the full distribution of mode velocities and their entanglement weights, rather than on the small-momentum behavior or the maximum velocity alone.

At $t/\ell=0.15$, the central contributions to the entropy and capacity are very small for $z=1$, with the dominant structures appearing on either side of the interval. For $z=10$, by contrast, a nonzero central structure is visible in both contours and in their difference. This behavior is consistent with the $z$-dependent velocity distribution and the possible overlap of contributions associated with the two boundaries in the quasi-particle picture. It should not, however, be interpreted as evidence that all modes propagate faster at larger $z$, since the low-momentum sector remains slow for $z>1$.

At the intermediate time, $t/\ell=0.35$, the distinction between entropy and capacity becomes more pronounced. For $z=1$, the contour of the entanglement entropy exhibits a central enhancement, which is also visible in the difference $s_A(i,t)-c_A(i,t)$, whereas the contour of the capacity of entanglement remains relatively small in the same region. For $z=5$ and $z=10$, the interior entropy profiles are smoother. Nevertheless, the central capacity contribution for $z=5$ exceeds those for the other two values of $z$. The ordering of the contours with respect to the dynamical exponent is therefore not uniform across positions, times, or entanglement measures.

This behavior can be understood from the different weights assigned by entropy and capacity to the post-quench modes~\cite{7cg6-m7dn}. In the critical fermionic quench, the occupation numbers of modes near the gapless points approach one-half. The single-mode entropy contribution is maximal in this limit, whereas the corresponding capacity contribution vanishes. For $z>1$, these momentum regions also contain slow modes. Consequently, entropy and capacity need not receive comparable contributions from the same momentum sectors, even though they are determined by the same evolving correlation matrix.

At $t/\ell=1$, both contours are approximately flat over a substantial portion of the interior, and the height of this region decreases as $z$ increases from $1$ to $5$ and then to $10$. The difference between the two contours is positive throughout most of the interior and likewise decreases with increasing $z$. This indicates that, at the positions and times shown, the entropy contribution exceeds the capacity contribution; it does not establish a general inequality between the contours. The quasi-particle predictions capture much of the interior structure, although visible discrepancies remain, particularly near the endpoints. As in the bosonic case, the approximate spatial flatness of the profiles at this time should not be identified with complete temporal saturation.

\section{Entanglement contours in Schr\"odinger theory}
\label{sec:schrodinger-contours}

\subsection{The model and the finite-density state}
\label{subsec:schrodinger-model-state}
In this section, we study entanglement contours in the spinless fermionic Schr\"odinger field theory for two subsystem geometries: intervals on the full line and intervals on the half-line. For the latter, we consider different physical boundary conditions. The corresponding Hamiltonian is
\begin{equation}
	H=\frac{1}{2m}\int_{\mathcal D}dx\,
	\partial_x\psi^\dagger(x)\,\partial_x\psi(x),
	\label{eq:schrodinger-hamiltonian}
\end{equation}
where $\mathcal D=\mathbb R$ for the full line and $\mathcal D=\mathbb R_+$ for the half-line. The single-particle dispersion is $\varepsilon(k)=k^2/(2m)$, and the equation of motion reads
\begin{equation}
	i\partial_t\psi(t,x)
	=-\frac{1}{2m}\partial_x^2\psi(t,x).
	\label{eq:schrodinger-equation-of-motion}
\end{equation}
Thus, the free theory has dynamical exponent $z=2$, while the nonzero density introduces a length scale into the state through the Fermi scale. We consider the zero-temperature limit of the Gibbs state at chemical potential $\mu>0$, following the finite-density formulation of \cite{Mintchev:2022xqh,Mintchev:2022yuo}. In this limit, the single-particle levels are occupied up to the Fermi energy, with
\begin{equation}
	k_F=\sqrt{2m\mu},
	\qquad
	n(k)=\Theta\!\left(\mu-\frac{k^2}{2m}\right).
	\label{eq:schrodinger-fermi-wave-number-occupation}
\end{equation}
The state considered here is Gaussian, so the reduced state and its entanglement properties can be obtained from the two-point correlator restricted to the subsystem~\cite{Mintchev:2022xqh,Eisler:2013,Peschel:2002yqj}.
On the full line, we choose the subsystem to be $A_{\mathrm L}=[-R,R]$. Filling the states with $-k_F\leq k\leq k_F$ gives the equal-time correlator
\begin{equation}
	C_{\mathrm L}(x,y)
	\equiv\langle\psi^\dagger(x)\psi(y)\rangle
	=\int_{-k_F}^{k_F}\frac{dk}{2\pi}\,e^{ik(y-x)}
	=\frac{\sin[k_F(x-y)]}{\pi(x-y)}.
	\label{eq:schrodinger-full-line-correlation-kernel}
\end{equation}
The diagonal value is defined by continuity, giving $C_{\mathrm L}(x,x)=k_F/\pi$, which is the uniform particle density.  The eigenvalues of the restricted operator, lying between zero and one, characterize the mixedness of the reduced state and the entanglement between the subsystem and its complement. After setting \(\eta=k_FR\) and rescaling the coordinates by \(R\), we obtain the following eigenvalue equation
\begin{equation}
	\begin{aligned}
		\int_{-1}^{1}dv\,\frac{\sin[\eta(u-v)]}{\pi(u-v)}f_n(\eta;v)
		&=\xi_n(\eta)f_n(\eta;u).
	\end{aligned}
	\label{eq:schrodinger-sine-kernel-spectral-problem}
\end{equation}
We choose the eigenfunctions to satisfy $\int_{-1}^{1}du\,f_i^*(\eta;u)f_j(\eta;u)=\delta_{ij}$. The spectrum depends only on $\eta$ and, for $\eta>0$, satisfies
\begin{equation}
	1>\xi_0>\xi_1>\cdots>0,
	\qquad
	\sum_{n=0}^{\infty}\xi_n
	=\frac{2\eta}{\pi}
	=\langle N_{A_{\mathrm L}}\rangle.
	\label{eq:schrodinger-sine-kernel-spectrum-trace}
\end{equation}
The trace relation shows that $\eta$ controls the mean particle number in the subsystem, as well as comparing the subsystem size with the Fermi length. The corresponding spectral problem is solved in terms of prolate spheroidal wave functions (PSWFs). With the normalization convention of \cite{Mintchev:2022xqh,Mintchev:2022yuo}
\begin{equation}
	\xi_n(\eta)=\frac{2\eta}{\pi}
	\bigl[R_{0n}(\eta,1)\bigr]^2,
	\qquad
	f_n(\eta;u)=\sqrt{n+\frac12}\,S_{0n}(\eta,u),
	\label{eq:schrodinger-pswf-spectrum-eigenfunctions}
\end{equation}
where $R_{0n}$ and $S_{0n}$ are the radial and angular PSWFs of order zero, respectively. The eigenfunctions have definite parity $f_n(\eta;-u)=(-1)^n f_n(\eta;u)$. In physical coordinates, the normalized eigenfunctions are
\begin{equation}
	\phi_n^{\mathrm L}(x)
	=\frac{1}{\sqrt R}f_n\!\left(\eta;\frac{x}{R}\right),
	\qquad -R\leq x\leq R.
	\label{eq:schrodinger-full-line-physical-eigenfunctions}
\end{equation}

On the half-line, the single-particle operator $-\partial_x^2/(2m)$ must be defined with a self-adjoint boundary condition at the origin to ensure unitary time evolution. The Robin family is written as $\partial_x\psi(0)=\vartheta\psi(0)$, with real parameter $\vartheta$. We consider the two limiting cases that introduce no independent boundary length scale~\cite{Mintchev:2022yuo}
\begin{equation}
\text{Neumann }(+):\quad\partial_x\psi_+(t,0)=0,\;\;\;\;\;\;\;\;\;\;
\text{Dirichlet }(-):\quad\psi_-(t,0)=0.
\label{eq:schrodinger-neumann-dirichlet-boundary-conditions}
\end{equation}
The Neumann condition sets the spatial derivative of the field to zero and allows a nonzero field value at the boundary, whereas the Dirichlet condition sets the field itself to zero. To see the consequence for particle transport, consider the current~\cite{Mintchev:2022xqh}
\begin{equation}
	j(x)=\frac{1}{2mi}
	\left[\psi^\dagger\partial_x\psi
	-(\partial_x\psi^\dagger)\psi\right].
	\label{eq:schrodinger-particle-current}
\end{equation}
Substitution of either boundary condition into this expression gives $j(0)=0$ and thus no particle current crosses the wall. The Neumann condition corresponds to $\vartheta=0$, whereas the Dirichlet condition is obtained in the limit $\vartheta\to\infty$. In these two cases, the field expansion is
\begin{equation}
	\psi_\pm(t,x)=\int_0^\infty\frac{dk}{2\pi}\,
	e^{-i\omega(k)t}\left(e^{ikx}\pm e^{-ikx}\right)a(k),
	\qquad \omega(k)=\frac{k^2}{2m}.
	\label{eq:schrodinger-half-line-field-expansion}
\end{equation}
The incoming and reflected waves combine with a positive sign for Neumann boundary conditions and a negative sign for Dirichlet boundary conditions. Filling the states with $0<k<k_F$ gives the kernels
\begin{equation}
	C_\pm(x,y)
	=\frac{\sin[k_F(x-y)]}{\pi(x-y)}
	\pm\frac{\sin[k_F(x+y)]}{\pi(x+y)}.
	\label{eq:schrodinger-half-line-correlation-kernels}
\end{equation}
The first term is the direct contribution, while the second is the contribution reflected from the boundary. For the interval $A_{\mathrm H}=[0,R]$ adjacent to the boundary the spectral problem becomes
\begin{equation}
	\int_0^1dv\,\left(\frac{\sin[\eta(u-v)]}{\pi(u-v)}
	\pm\frac{\sin[\eta(u+v)]}{\pi(u+v)}\right)f_n^\pm(\eta;v)
	=\xi_n^\pm(\eta)f_n^\pm(\eta;u).
	\label{eq:schrodinger-half-line-spectral-problem}
\end{equation}
Parity links the half-line and full-line spectra: Neumann boundary conditions select the even modes, whereas Dirichlet boundary conditions select the odd modes, i.e.,
\begin{equation}
	\xi_n^+(\eta)=\xi_{2n}(\eta),
	\qquad
	\xi_n^-(\eta)=\xi_{2n+1}(\eta).
	\label{eq:schrodinger-half-line-parity-resolved-spectrum}
\end{equation}
Moreover, after fixing the normalization condition the eigenfunctions are
\begin{equation}
	\begin{aligned}
		f_n^+(\eta;u)&=\sqrt2\,f_{2n}(\eta;u),
		&f_n^-(\eta;u)&=\sqrt2\,f_{2n+1}(\eta;u),\\
		\phi_n^\pm(x)&=\frac{1}{\sqrt R}
		f_n^\pm\!\left(\eta;\frac{x}{R}\right),
		&0&\leq x\leq R.
	\end{aligned}
	\label{eq:schrodinger-half-line-normalized-eigenfunctions}
\end{equation}
The total entropy and capacity are evaluated using the fermionic mode contribution functions in Eqs.~\eqref{eq:fermionic-entanglement-entropy} and \eqref{eq:fermionic-capacity-of-entanglement}.

\subsection{Entanglement entropy and capacity contours}
\label{subsec:schrodinger-physical-interpretation}

For the spatial contours, we apply the fermionic construction of \cite{Chen:2014,Arias:2023kni}, summarized in Eqs.~\eqref{eq:fermionic-mode-participation-function} and \eqref{eq:fermionic-entropy-capacity-contours}, to the single-component field considered here. We use $i$ to denote the continuous distance from the left endpoint of the subsystem: $i=x+R$ on the full line and $i=x$ on the half line. Thus $\ell_{\mathrm L}=2R$ and $\ell_+=\ell_-=R$. The continuum mode participation function used in this work is
\begin{equation}
p_n^{\mathrm L}(i)=\left|\phi_n^{\mathrm L}(i-R)\right|^2,\;\;
		0\leq i\leq2R,\;\;\;\;\;\;\;\;\;p_n^\pm(i)=\left|\phi_n^\pm(i)\right|^2,\;\;
		0\leq i\leq R,
	\label{eq:schrodinger-continuum-mode-participation-function}
\end{equation}
where $\int_0^{\ell_g}di\,p_n^g(i)=1$ with $g\in\{\mathrm L,+,-\}$. The single-component version of Eq.~\eqref{eq:fermionic-mode-participation-function} is used here, so there is no sum over spinor components. In Eq.~\eqref{eq:fermionic-entropy-capacity-contours}, we replace the mode participation function and correlation eigenvalues by $p_n^g(i)$ and $\xi_n^g$, respectively, with $\xi_n^{\mathrm L}=\xi_n$ and $n\geq 0$. Spatial sums in the normalization and contour sum rules are replaced by integrals over the physical subsystem. The correlation eigenvalues and eigenfunctions are taken from the spectral problems in \cite{Mintchev:2022xqh,Mintchev:2022yuo}. With this convention, $s_{A,g}(i)$ and $c_{A,g}(i)$ are densities per unit physical length. The coordinate $r=i/\ell_g$ only specifies a relative position. If the densities are instead defined with respect to $dr$, their relation to the physical densities is fixed by the change of integration variable:
\begin{equation}
	\widehat s_{A,g}(r)=\ell_g\,s_{A,g}(\ell_g r),
	\qquad
	\widehat c_{A,g}(r)=\ell_g\,c_{A,g}(\ell_g r),
	\qquad 0\leq r\leq1.
	\label{eq:schrodinger-contour-density-coordinate-conversion}
\end{equation}

The full-line problem separates into even and odd sectors, while each half-line boundary condition selects one of these sectors. For the total R\'enyi entropies, this gives the exact relation~\cite{Mintchev:2022yuo}
\begin{equation}
	S_{[-R,R],\mathrm L}^{(\alpha)}
	=S_{[0,R],+}^{(\alpha)}+S_{[0,R],-}^{(\alpha)}.
	\label{eq:schrodinger-line-half-line-renyi-relation}
\end{equation}
This relation compares the geometries at the same $R$ and $k_F$: the interval on the line has length $2R$, whereas each interval adjacent to the half-line boundary has length $R$. Each half-line entropy contains only one parity sector and is not, in general, exactly half of the full-line entropy. For $\eta\gg1$ and fixed positive R\'enyi index $\alpha$, the leading terms are
\begin{equation}
		S_{\mathrm L}^{(\alpha)}
		=\frac16\left(1+\frac1\alpha\right)\ln(4\eta)+O(1),\;\;\;\;\;\;\;\;
		S_\pm^{(\alpha)}
		=\frac1{12}\left(1+\frac1\alpha\right)\ln(4\eta)+O(1).
	\label{eq:schrodinger-large-eta-renyi-asymptotics}
\end{equation}
The full-line interval has two entangling points, at \(x=\pm R\). The interval adjacent to the wall has one, at \(x=R\).
 For the total von Neumann entropy, a further distinction is established in \cite{Mintchev:2022xqh,Mintchev:2022yuo}: it increases monotonically with $\eta$ on the line, whereas it exhibits oscillatory behavior on the half line. In the large-$\eta$ expansion on the half line, the first decaying correction can be expressed through the Friedel oscillations of the particle density evaluated at the entangling point. 

\begin{figure}[h!]
	\begin{center}
		\includegraphics[scale=0.4]{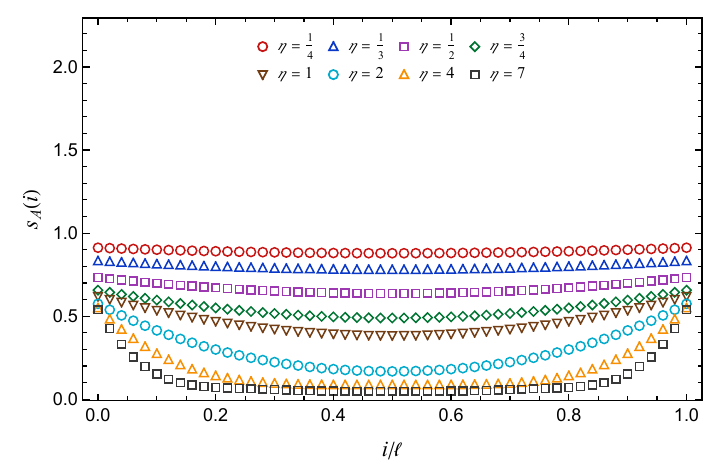}
		\includegraphics[scale=0.4]{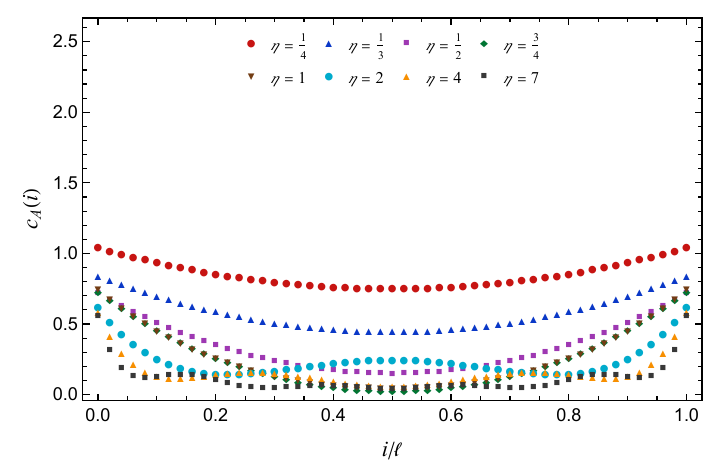}
		\includegraphics[scale=0.4]{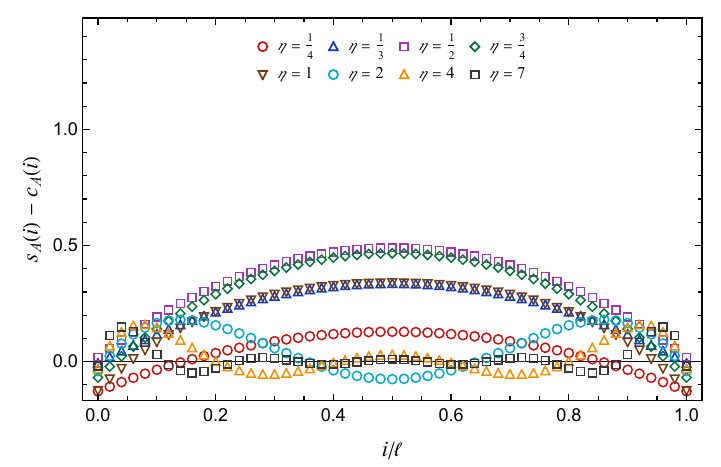}
	\end{center}
	\caption{The contours of the entanglement entropy and the capacity of entanglement and their difference in Schr\"odinger field theory on the full-line, for several values of $\eta$.}
	\label{fig:sAcASchroLine}
\end{figure}

\begin{figure}[h!]
	\begin{center}
		\includegraphics[scale=0.4]{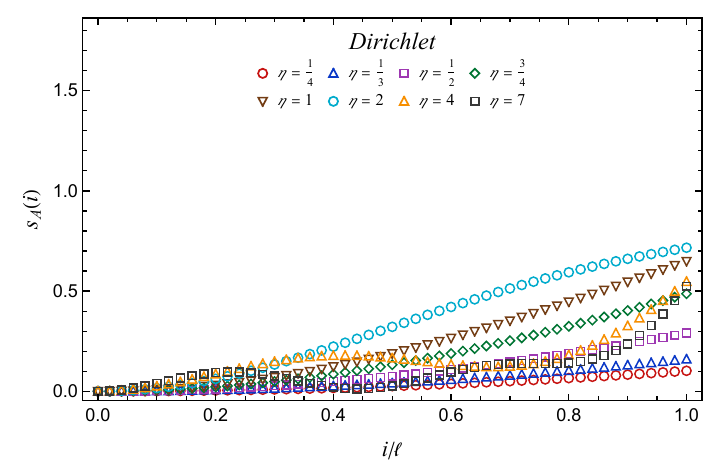}
		\includegraphics[scale=0.4]{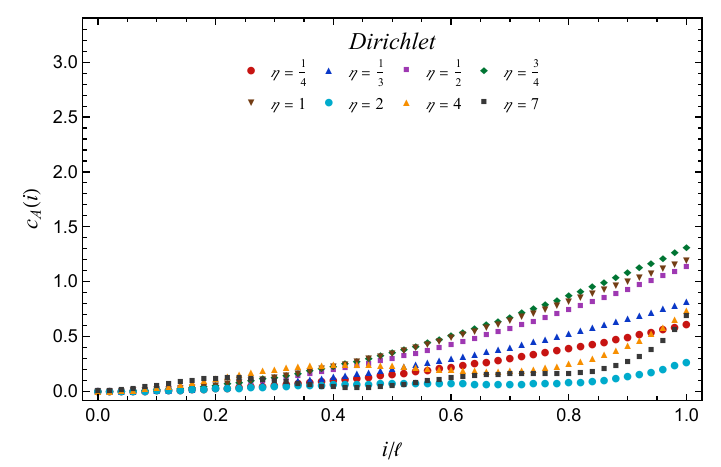}
		\includegraphics[scale=0.4]{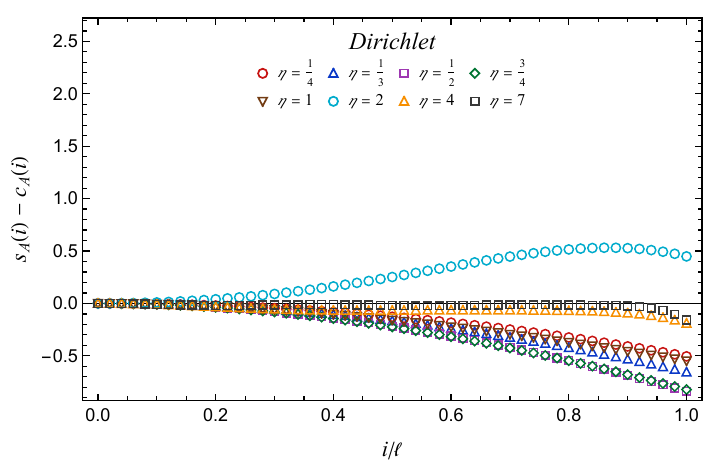}
	\end{center}
\caption{The contours of the entanglement entropy and the capacity of entanglement and their difference in Schr\"odinger field theory on the half line with Dirichlet boundary condition.}
	\label{fig:sAcASchroHalfLineDir}
\end{figure}

\begin{figure}[h!]
	\begin{center}
		\includegraphics[scale=0.4]{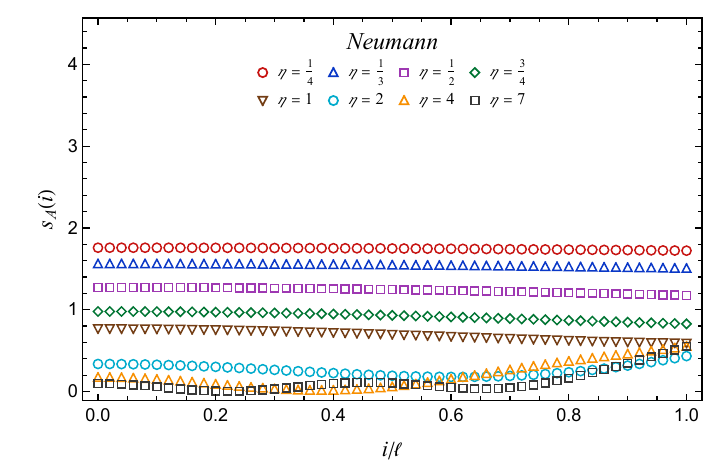}
		\includegraphics[scale=0.4]{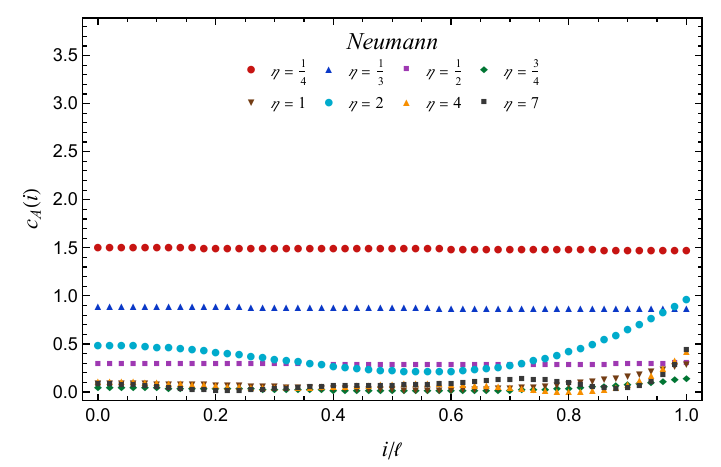}
		\includegraphics[scale=0.4]{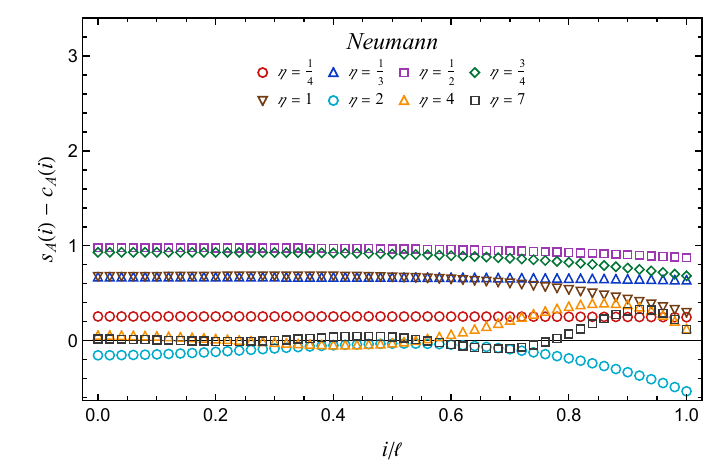}
	\end{center}
	\caption{The contours of the entanglement entropy and the capacity of entanglement and their difference in Schr\"odinger field theory on the half line with Neumann boundary condition.}
	\label{fig:sAcASchroHalfLineNeu}
\end{figure}

The profiles in figures~\ref{fig:sAcASchroLine}-\ref{fig:sAcASchroHalfLineNeu} represent contours per unit physical length, plotted against the relative coordinate $i/\ell_g$, as specified in Eq.~\eqref{eq:schrodinger-contour-density-coordinate-conversion}. In our numerical results, we fix $k_F=1$ and vary $\eta$, which corresponds to varying the subsystem size. The horizontal coordinate measures the relative distance from the left endpoint, with $0\leq i\leq\ell_g$.
Since varying $\eta$ at fixed $k_F$ also changes the subsystem length, a decrease in the contour height does not by itself imply a decrease in the corresponding total quantity.

Figure~\ref{fig:sAcASchroLine} shows the contours of the entanglement entropy and the capacity of entanglement on the full-line for several values of $\eta$. The profiles are symmetric about $i/\ell_{\mathrm L}=1/2$ which follows directly from the parity relation. For $\eta<1$, the entropy contribution is broadly distributed across the interval and has relatively weak spatial variations. With increasing $\eta$, the central contribution decreases and the contrast between the boundary and interior regions becomes more pronounced. The capacity contour develops interior maxima and minima, and the difference between the two contours changes sign in parts of the interval.

Figures~\ref{fig:sAcASchroHalfLineDir} and~\ref{fig:sAcASchroHalfLineNeu} show the corresponding half-line profiles for Dirichlet and Neumann boundary conditions, respectively. In this geometry, the origin is a physical wall and the other endpoint is the entangling point. Reflection symmetry about the midpoint is therefore not imposed by the geometry. For the contour definition in Eq.~\eqref{eq:schrodinger-continuum-mode-participation-function}, the odd modes selected by the Dirichlet condition vanish at the wall, so both contours vanish there. The Neumann condition instead selects even modes, which can remain nonzero at the wall; its contour contributions therefore need not vanish there. The half-line figures show interior extrema and regions where the entropy--capacity difference has opposite signs. 

\section{Entanglement contours in a nonlocal scalar field theory}
\label{sec:nonlocal}

Nonlocal field theories provide a setting in which entanglement can extend beyond the vicinity of the subsystem boundary. In this section we consider a scalar field theory in one spatial dimension whose Hamiltonian contains a nonlocal spatial operator. The ground-state entanglement entropy exhibits volume-law scaling for subsystem sizes below a characteristic scale determined by the nonlocality parameters~\cite{Shiba:2014}. While the total entropy characterizes the overall amount of entanglement, it does not reveal how this contribution is distributed within the subsystem. The entanglement contours provide a spatially resolved description and thus allow us to investigate the structure underlying the volume-law behavior. The nonlocal scalar theory is defined by the Hamiltonian
\begin{equation}
	H=\frac12\int dx
	\left[
	(\partial_t\phi)^2+
	\phi\,e^{\lambda(-\partial_x\partial^x)^{\omega/2}}\phi
	\right].
	\label{eq:nlc-hamiltonian}
\end{equation}
The nonlocality enters through the spatial operator, whereas the temporal kinetic term remains quadratic in time derivatives. Consequently, the canonical momentum retains its standard form, $\pi=\partial_t\phi$. The parameter $\lambda$ controls the strength of the nonlocal modification, while $\omega$ determines its momentum dependence. In particular, the exponential operator modifies the spatial part of the dispersion relation without changing the second-order time evolution. Since the Hamiltonian is quadratic in the field and its conjugate momentum, its ground state is Gaussian and can be treated using the bosonic framework introduced in section \ref{subsec:bosonic-gaussian-framework}. A Fourier transformation diagonalizes the spatial operator of the discretized theory, reducing the Hamiltonian to a set of independent harmonic oscillators. Their ground-state correlators determine the spatial correlation functions
\begin{equation}
	X_{mn}
	=\frac1{4\pi}\int_{-\pi}^{\pi}
	\frac{e^{\mathrm{i}k(m-n)}}{\Omega_k}\,dk,\;\;\;\;\;\;\;\;
	P_{mn}
	=\frac1{4\pi}\int_{-\pi}^{\pi}
	\Omega_k e^{\mathrm{i}k(m-n)}\,dk,
	\label{eq:nlc-spatial-correlators}
\end{equation}
where $\Omega_k=\exp\!\left[\frac \lambda2\left(4\sin^2\frac{k}{2}\right)^{\omega/2}\right]$ is the frequency of the oscillator with momentum $k$. Restricting these correlators to the subsystem, the symplectic eigenvalues $\xi_k$ are obtained from the spectrum of $\sqrt{XP}$. The total entropy and capacity then follow from Eq.~\eqref{eq:bosonic-entropy-capacity-spectral-sums}, using the bosonic mode functions defined in Eqs.~\eqref{eq:bosonic-entropy-mode-function} and \eqref{eq:bosonic-capacity-mode-function}.

The corresponding spatial contours are constructed according to Eq.~\eqref{eq:bosonic-entropy-capacity-contours}, with the mode participation functions obtained from the covariance matrix through Eq.~\eqref{eq:bosonic-mode-participation-function}. In addition to their normalization over the subsystem sites, the participation functions satisfy $\sum_k p_k(i)=1$ at each site, as follows from the orthogonality of $K$. Consequently, both contours are nonnegative and their sums over the subsystem sites reproduce the corresponding total entropy and capacity.

Before turning to the numerical results, we examine the large-$\xi$ behavior of the bosonic mode contributions. Expanding the functions in Eqs.~\eqref{eq:bosonic-entropy-mode-function} and~\eqref{eq:bosonic-capacity-mode-function} for $\xi\gg1$ gives
\begin{equation}
		s(\xi)
		=\log\xi+1-\frac1{24\xi^2}+O(\xi^{-4}),\;\;\;\;\;\;\;\;\;
		c(\xi)
		=1-\frac1{12\xi^2}+O(\xi^{-4}).
	\label{eq:nlc-single-mode-expansions}
\end{equation}
Thus, the entropy contribution continues to grow with $\xi$, whereas the capacity contribution approaches unity.
Indeed, this distinction is consistent with the different roles of the two quantities. The capacity of entanglement is the variance of the modular Hamiltonian and therefore provides information about its fluctuations in the reduced state. For a bosonic mode the single-mode modular energy becomes small; the single-mode capacity approaches unity, whereas the entropy increases logarithmically~\cite{Arias:2023kni}. To determine the spectral scale associated with this behavior, we now restrict the analysis to $\omega=2$. In this case $\Omega_k=e^{2\lambda\sin^2(k/2)}$ and hence
using the integral representation of the modified Bessel function the correlators in equation~\eqref{eq:nlc-spatial-correlators} can be expressed in terms of Bessel functions of the first kind
\begin{equation}
		X_{mn}
		=\frac12e^{-\lambda}(-\mathrm{i})^{m-n}J_{m-n}(\mathrm{i}\lambda),\;\;\;\;\;\;\;\;\;
		P_{mn}
		=\frac12e^\lambda\mathrm{i}^{m-n}J_{m-n}(\mathrm{i}\lambda).
	\label{eq:nlc-bessel-correlators}
\end{equation}
Using \(J_d(i\lambda)=i^d I_d(\lambda)\), we obtain the following expression for the matrix product \(XP\) restricted to the subsystem
\begin{equation}
	(XP)_{mn}
	=\frac14
	\sum_{j=1}^{\ell}
	(-1)^{j-n}
	I_{m-j}(\lambda)I_{j-n}(\lambda).
	\label{eq:nlc-XP-bessel-I}
\end{equation}
For large $\lambda$ and fixed order $d$, the Bessel expansion is $J_d(\mathrm{i}\lambda)\sim\mathrm{i}^{d}
	\frac{e^\lambda}{\sqrt{2\pi \lambda}}$ which makes the exponential structure of the correlators and their product explicit. To connect this structure to the contours, in $\lambda \rightarrow\infty$ we denote the largest symplectic eigenvalue by $\xi_{\max}$. Thus the leading behavior of the spectral analysis and total quantities are as follows \cite{MohammadiMozaffar:2024uiy}
\begin{equation}
	\log\xi_{\max}\sim \lambda,
	\qquad
	S_A\sim\ell\log\xi_{\max},
	\qquad
	C_A\longrightarrow\ell.
	\label{eq:nlc-reference-leading-results}
\end{equation}
Using the above expressions at leading order, the corresponding contour relations take the form
\begin{equation}
		s_A(i)
		\sim\sum_kp_k(i)\log\xi_{\max}
		=\log\xi_{\max},\;\;\;\;\;\;\;\;\;\;\;
		c_A(i)
		\sim\sum_kp_k(i)
		=1.
	\label{eq:nlc-leading-contour-relations}
\end{equation}
Thus, in the limit $\lambda\to\infty$, the contour of the entanglement entropy becomes parametrically larger than the contour of the capacity of entanglement. Although we illustrate this behavior for $\omega=2$, the argument extends to general values of $\omega$. The passage from the total quantities to their spatial contours follows from the non-negativity and normalization of the mode participation functions, together with the additivity of the contour construction. In particular, the entropy mode function is monotonically increasing with the symplectic eigenvalue, whereas the capacity mode function approaches unity at large eigenvalues. Further, the entropy mode function is increasing in the symplectic eigenvalue $s'(\xi)>0$. It follows that $s_A(i)\leq s(\xi_{\max})$. Since all differences $s(\xi_{\max})-s_A(i)$ are nonnegative, contour additivity gives
\begin{equation}
	0\leq s(\xi_{\max})-s_A(i)
	\leq\ell s(\xi_{\max})-S_A.
	\label{eq:nlc-entropy-deficit-bound}
\end{equation}
Using $s(\xi_{\max})\sim\log\xi_{\max}$ and Eq.~\eqref{eq:nlc-reference-leading-results}, the right-hand side of the above equation divided by $\log\xi_{\max}$, tends to zero. Therefore,
\begin{equation}
	\frac{s_A(i)}{\log\xi_{\max}}\longrightarrow1,
	\label{eq:nlc-entropy-largest-eigenvalue-limit}
\end{equation}
which is consistent with Eq. \eqref{eq:nlc-leading-contour-relations}. The modular-energy representation of the single-mode capacity gives \(0\le c(\xi)\le1\).
 The nonnegativity and normalization of the mode participation function yield the same bound at each site $0\leq c_A(i)\leq1$. Summing the deviations of the site contributions from unity gives
\begin{equation}
	\sum_{i=1}^{\ell}[1-c_A(i)]=\ell-C_A,
	\label{eq:nlc-total-capacity-deficit}
\end{equation}
and hence
\begin{equation}
	0\leq1-c_A(i)\leq\ell-C_A.
	\label{eq:nlc-capacity-deficit-bound}
\end{equation}
Since $C_A\to\ell$, the contour of the capacity of entanglement approaches unity at every site which is consistent with Eq. \eqref{eq:nlc-leading-contour-relations}.

Turning back to $\omega=2$ case, using $\log\xi_{\max}\sim \lambda$, we obtain the asymptotic contour relations in terms of the nonlocality parameter:
\begin{equation}
s_A(i;\lambda)=\lambda[1+o(1)],\;\;\;\;\;\;\;	c_A(i;\lambda)=1+o(1),	\qquad\lambda\to\infty,\quad\ell\ \text{fixed}.
	\label{eq:nlc-final-contours-lambda}
\end{equation}
Note that the result establishes the leading behavior of the contours but does not determine the subleading spatial dependence of the contour of the entanglement entropy and site dependence may therefore remain in terms subleading to $\lambda$, whereas the contour of the capacity of entanglement approaches unity at every site. The local ratio consequently behaves as
\begin{equation}
    \frac{c_A(i;\lambda)}{s_A(i;\lambda)}\sim\frac{1}{\lambda}.
    \label{eq:nlc-local-capacity-entropy-ratio}
\end{equation}
Hence, for large $\lambda$, the contour of the entanglement entropy becomes parametrically larger than the contour of the capacity of entanglement, $c_A\ll s_A$. This behavior is reminiscent of the reduced density matrix approaching a maximally mixed state as the correlations between lattice sites become stronger~\cite{MohammadiMozaffar:2024uiy}.

\begin{figure}[h!]
	\begin{center}
		\includegraphics[scale=0.6]{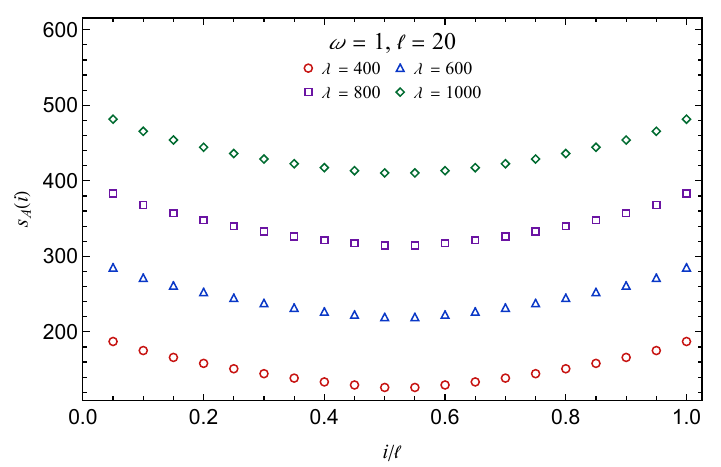}
		\hspace*{0.5cm}
		\includegraphics[scale=0.6]{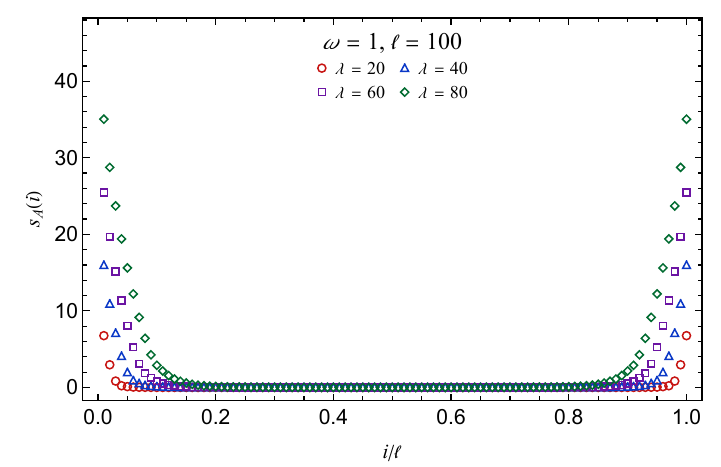}
	\end{center}
	\caption{The contours of the entanglement entropy in the non-local scalar theory in the $\ell \ll \lambda$ (left) and $\ell \gg \lambda$ (right) regimes with $\omega=1$.}
	\label{fig:entropyw1}
\end{figure}
\begin{figure}[h!]
	\begin{center}
		\includegraphics[scale=0.6]{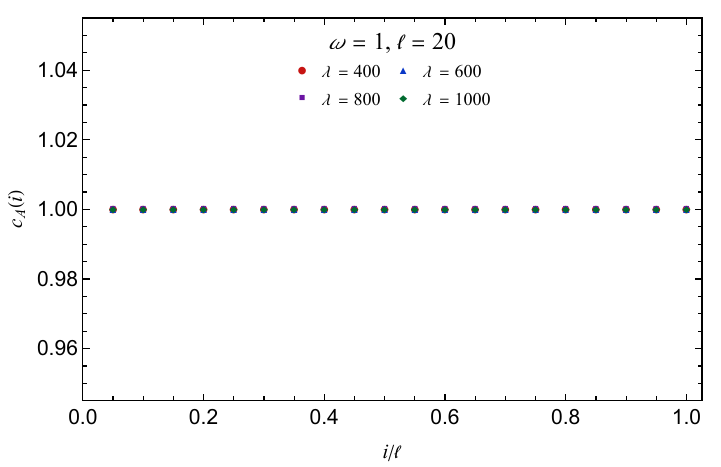}
		\hspace*{0.5cm}
		\includegraphics[scale=0.6]{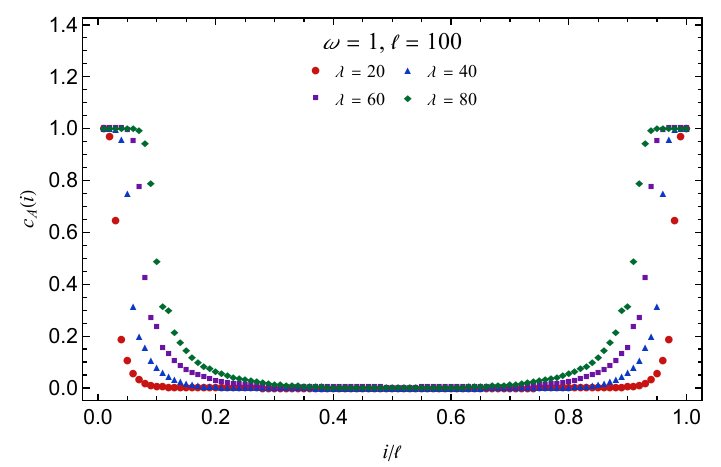}
	\end{center}
	\caption{The contours of the capacity of entanglement in non-local scalar theory in $\ell \ll \lambda$ (left) and $\ell \gg \lambda$ (right) regimes with $\omega = 1$.}
	\label{fig:capacityw1}
\end{figure}
\begin{figure}[h!]
	\begin{center}
		\includegraphics[scale=0.6]{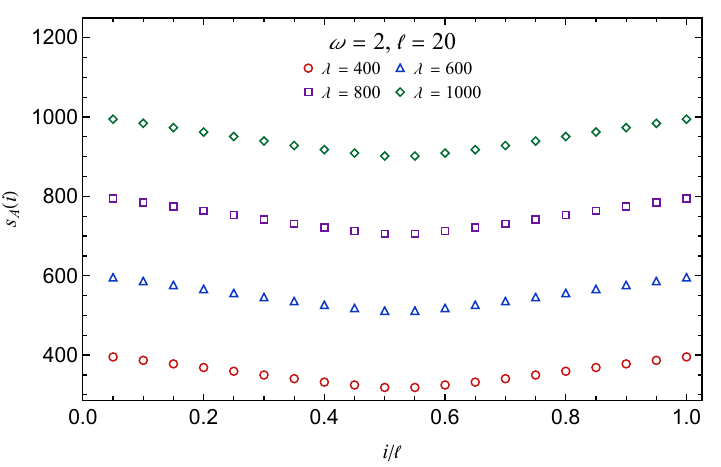}
		\hspace*{0.5cm}
		\includegraphics[scale=0.6]{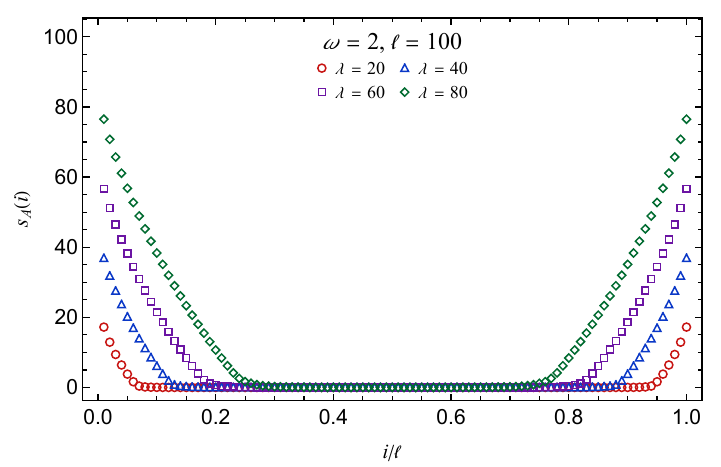}
	\end{center}
	\caption{The contours of the entanglement entropy in non-local scalar theory in $\ell \ll \lambda$ (left) and $\ell \gg \lambda$ (right) regimes with $\omega = 2$.}
	\label{fig:entropyw2}
\end{figure}
\begin{figure}[h!]
	\begin{center}
		\includegraphics[scale=0.6]{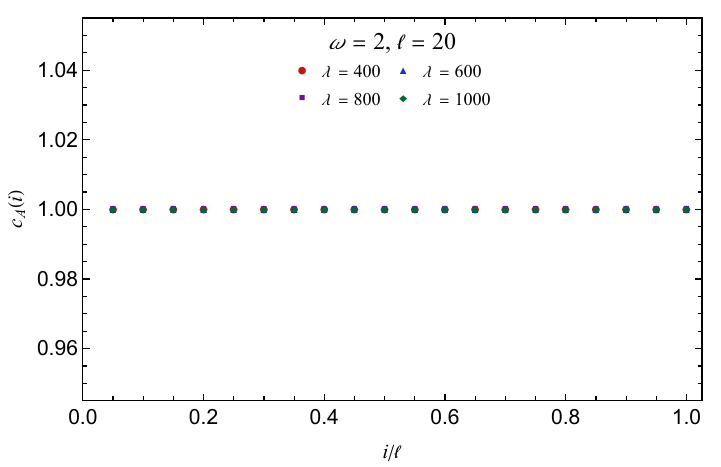}
		\hspace*{0.5cm}
		\includegraphics[scale=0.6]{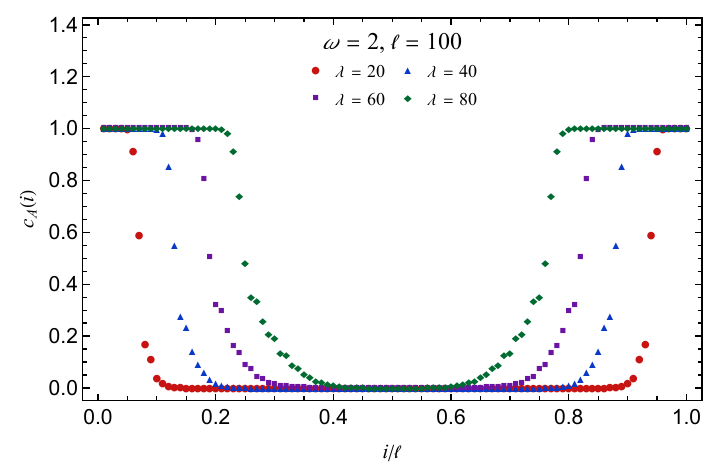}
	\end{center}
	\caption{The contours of the capacity of entanglement in non-local scalar theory in $\ell \ll \lambda$ (left) and $\ell \gg \lambda$ (right) regimes with $\omega = 2$.}
	\label{fig:capacityw2}
\end{figure}

The contours of the entanglement entropy and the capacity of entanglement are shown in figures~\ref{fig:entropyw1}--\ref{fig:capacityw2} for several parameter values, providing a numerical illustration of the scaling behavior discussed above. 
Figure~\ref{fig:entropyw1} shows the contours of the entanglement entropy for $\omega=1$. In the regime $\ell\ll\lambda$ (left panel), $s_A(i)$ remains appreciable throughout the subsystem. Although the contributions are enhanced near the boundaries, the central minimum remains sizable, indicating that the entropy is distributed across the interval rather than concentrated near a few boundary sites. Increasing $\lambda$ enhances the contour throughout the subsystem, so that both its boundary and interior regions contribute to the growth of the total entropy. This broadly distributed profile is consistent with the volume-law behavior. In the opposite regime, $\ell\gg\lambda$ (right panel), the contributions are predominantly concentrated near the two boundaries, while the contour is considerably suppressed in the central region. Increasing $\lambda$ enhances the boundary peaks and extends the region over which the contour remains appreciable. Thus, nonlocality affects not only the magnitude of the boundary contributions but also their spatial extent within the subsystem.

Figure~\ref{fig:capacityw1} shows the corresponding contours of the capacity of entanglement. In the regime $\ell\ll\lambda$, the curves nearly overlap and remain close to unity throughout the subsystem, consistent with $C_A\simeq\ell$. In the opposite regime, $\ell\gg\lambda$, the contour exhibits near-unity plateaus near the boundaries and decreases toward the center. Increasing $\lambda$ primarily broadens the regions with appreciable contributions, while leaving the plateau heights nearly unchanged.

Figure~\ref{fig:entropyw2} shows that increasing $\omega$ from one to two enhances the contour of the entanglement entropy at fixed $\lambda$ and $\ell$. In the left panel, the contour remains appreciable throughout the subsystem, with the enhancement extending across both the interior and boundary regions. In the right panel, the region of appreciable contributions extends farther into the subsystem than for $\omega=1$. This behavior reflects the change in the correlation structure and the distribution of effective modes induced by the nonlocal operator. Nevertheless, the central contributions remain considerably smaller than those near the boundaries, and the contour retains its predominantly boundary-dominated profile.

Figure~\ref{fig:capacityw2} shows that, for $\omega=2$, the contour of the capacity of entanglement is again nearly uniform and close to unity in the left panel. Comparison with figure~\ref{fig:capacityw1} indicates that its magnitude is only weakly sensitive to variations in $\lambda$ and $\omega$, in contrast to the contour of the entanglement entropy. The main difference appears in the right panel, where the near-saturation region around each boundary extends farther into the subsystem for $\omega=2$. Thus, the increase in the total capacity relative to the $\omega=1$ case is reflected primarily in a larger number of sites with appreciable contributions, rather than in an increase in the height of the boundary plateaus.

To assess finite-size effects in the boundary-dominated regime, we also evaluated the total entropy and capacity for $\omega=1$ at $\ell=300$. For $\lambda=20, 40, 60, 80$, increasing the subsystem length from $100$ to $300$ changes the total entropy by less than $0.036\%$ and the total capacity by less than $0.143\%$. These small variations indicate that, for the parameters considered, the total quantities at $\ell=100$ are already close to their saturation values. This is consistent with the previously observed profiles, which are dominated by contributions near the two entangling boundaries, while the central region contributes comparatively little. Consequently, increasing the subsystem length has only a small effect on the contour sums. This saturation does not, however, imply pointwise agreement between the contours plotted as functions of $i/\ell$: a region of approximately fixed width in lattice units occupies a progressively smaller fraction of the normalized interval as $\ell$ increases.

In the model under consideration, $\omega$ determines the momentum dependence of the spatial operator, while $\lambda$ controls the strength and scale of nonlocal correlations. The total entropy and capacity exhibit the following approximate scaling behaviors in the two regimes~\cite{Shiba:2014,MohammadiMozaffar:2024uiy}
\begin{equation}
	\begin{aligned}
		\ell \ll \lambda:\qquad
		&S_A \sim \alpha_{\omega} \lambda\ell,
		&\qquad C_A \sim \ell,
		\\
		\ell \gg \lambda:\qquad
		&S_A \sim \beta_{\omega} \lambda^2,
		&\qquad C_A \sim \gamma_{\omega} \lambda.
	\end{aligned}
\end{equation}
Here, $\alpha_{\omega}$ determines the coefficient of the volume-law entropy, while $\beta_{\omega}$ and $\gamma_{\omega}$ govern the saturation values of the entropy and capacity, respectively. Thus, both quantities exhibit volume-law scaling for $\ell\ll\lambda$, whereas for $\ell\gg\lambda$ they become independent of the subsystem size. Our contour results provide a spatial interpretation of these scaling behaviors: for $\ell\ll\lambda$, appreciable contributions extend throughout the subsystem, whereas for $\ell\gg\lambda$ they become concentrated near the entangling boundaries. This boundary-dominated profile accounts for the saturation of the total quantities with increasing subsystem size. The contours therefore reveal how the contributions encoded in the entanglement spectrum are distributed spatially through the mode participation functions.

\section{Conclusions and discussions}\label{sec:diss}

We have investigated the spatial contours of entanglement entropy and capacity in bosonic and fermionic Lifshitz theories, the finite-density Schr\"odinger field theory on the line and half-line, and a spatially nonlocal scalar field theory. In all four settings, the Gaussian structure makes it possible to express the total quantities in terms of correlation spectra and to resolve their mode contributions spatially using the corresponding mode participation functions. The results show that entropy and capacity, although constructed from the same reduced-state data, can have markedly different spatial profiles.

In the massive bosonic Lifshitz ground state, both contours are largest near the entangling boundaries. Increasing the dynamical exponent enhances the boundary contour of entanglement entropy and extends the region with appreciable contributions, while the capacity of entanglement changes more moderately in amplitude. The difference between the two contours changes its dominant sign across the cases studied, showing that their relative ordering depends on both the dynamical exponent and position. In the fermionic ground state, increasing the dynamical exponent broadens the region with appreciable contributions but does not increase the contour of the capacity of entanglement uniformly. The entropy--capacity difference can be positive near the boundaries and negative farther inside the subsystem. These distinct responses follow from the different bosonic and fermionic mode participation functions.

Following global mass quenches in both Lifshitz models, the contour profiles develop time-dependent spatial structures governed by the mode velocities and their entropy and capacity weights. The quasi-particle picture reproduces the overall evolution, although discrepancies remain near the boundaries and in some transition regions. In the fermionic model, a central entropy enhancement can coexist with a capacity minimum. For the parameter ranges and times displayed, some interior regions become approximately flat; this observation alone does not establish final saturation.

In the finite-density Schr\"odinger theory, varying $\eta=k_FR$ at fixed $k_F$ changes the subsystem size and reorganizes the contours. On the full line, the profiles are symmetric, and the contour of the entanglement entropy is comparatively uniform for the smallest $\eta$ examined. On the half-line, the physical wall distinguishes the two boundary conditions: both contours vanish at a Dirichlet wall, whereas the Neumann contours can remain nonzero there. The capacity profiles exhibit interior extrema, and the entropy--capacity difference changes sign in parts of the subsystem. The comparison between the line and half-line geometries must account for their different physical interval lengths at equal $\eta$.

In the nonlocal scalar theory, the numerical profiles show a change from contributions distributed across the subsystem to profiles dominated by the entangling boundaries. For $\omega=2$ at fixed subsystem size, the leading total-quantity behavior and the contour bounds imply that the contour of the entanglement entropy grows linearly with the nonlocality parameter, while the capacity contour approaches unity uniformly over the sites. The result fixes the leading behavior but leaves the subleading spatial dependence of the contour of the entanglement entropy undetermined. For the boundary-dominated profiles, increasing the nonlocality parameter broadens the regions with appreciable contributions, while the capacity near the boundaries remains close to its limiting value.

These results demonstrate that contour profiles contain information that is lost when the contributions are summed over the subsystem. Their interpretation, however, depends on the contour prescription: non-negativity and normalization alone do not ensure a unique spatial decomposition~\cite{Arias:2023kni}. Further analytical investigations of the subleading behavior at large nonlocality, the limiting regimes of the finite-density Schr\"odinger theory, and the long-time evolution of Lifshitz quenches would provide a more complete understanding of the present results. In particular, extending the analysis to larger subsystems and later times would help distinguish approximately uniform contour profiles from genuine saturation and clarify the deviations from quasi-particle predictions.

More broadly, the present results motivate extending the spatially resolved approach to other aspects of quantum information and correlations in nonrelativistic theories. It would be interesting to investigate analogous spatial decompositions for quantities such as mutual information, logarithmic negativity, and multipartite entanglement measures, including multi-entropy~\cite{Gadde:2022cqi}. A further direction is to investigate the relation between entanglement contours and quantum complexity measures, such as circuit complexity and Krylov complexity, in nonrelativistic theories~\cite{Vasli:2023syq,Imani:2025etp,BitaghsirFadafan:2026lek}. Although these measures need not admit a natural spatial decomposition, comparing their global behavior with the spatial structure of entanglement may provide complementary probes of information spreading and operator growth. Extending the present contour construction to long-range harmonic systems and their nonequilibrium dynamics would provide an interesting direction for future investigation~\cite{Nezhadhaghighi:2012vz,Nezhadhaghighi:2014pwa}. Together with extensions to finite temperature, multiple intervals, and interacting theories, such investigations could broaden our understanding of the organization and dynamics of quantum information in nonrelativistic systems.

\subsection*{Acknowledgements}
SK would like to thank the School of Quantum Physics and Matter of IPM for hospitality during this work. SK is also grateful to Ali Mollabashi for his support.
Portions of the text were revised with the assistance of ChatGPT (OpenAI) to improve English expression. The work of M. Reza Mohammadi Mozaffar is supported by the Iran National Science Foundation (INSF) under project No. 40403689.

\end{document}